\documentclass[reprint, superscriptaddress, amsmath, amssymb, aps, prx]{revtex4-2}

\usepackage{graphicx}
\usepackage{bm}
\usepackage{placeins}
\usepackage[dvipsnames]{xcolor}
\usepackage{hyperref}
\hypersetup{colorlinks=true, linkcolor=MidnightBlue, citecolor=PineGreen, urlcolor=MidnightBlue}
\usepackage{cleveref}
\crefname{equation}{Eq.}{Eqs.}
\crefname{figure}{Fig.}{Figs.}
\crefname{section}{Sec.}{Secs.}
\crefname{appendix}{Appendix}{Appendices}
\crefname{subappendix}{Appendix}{Appendices}
\crefname{table}{Table}{Tables}
\Crefname{equation}{Equation}{Equations}
\Crefname{figure}{Figure}{Figures}
\Crefname{section}{Section}{Sections}
\Crefname{appendix}{Appendix}{Appendices}
\Crefname{table}{Table}{Tables}

\graphicspath{{figures/}{../method/figures/}{../results_A/figures/}{../results_B/figures/}{../results_C/figures/}{../app_cavity/figures/}{../app_performance/figures/}}

\begin{document}

\title{A TWA solver of open quantum many-body dynamics beyond Lindblad paradigm}

\author{Juan E. Ardila-García}
\email{juardilag@unal.edu.co}
\affiliation{Departamento de Física, Universidad Nacional de Colombia, Bogotá, 111321, Colombia}

\author{Hossein Hosseinabadi}
\affiliation{Max Planck Institute for the Physics of Complex Systems, 01187 Dresden, Germany}

\author{Michael F. O'Keeffe}
\affiliation{NVIDIA Corporation, 2788 San Tomas Expressway, Santa Clara, 95051, CA, USA}

\author{Herbert Vinck-Posada}
\affiliation{Departamento de Física, Universidad Nacional de Colombia, Bogotá, 111321, Colombia}

\author{Martino Stefanini}
\affiliation{ICTP South American Institute for Fundamental Research, Instituto de Física Teórica, UNESP - Universidade Estadual Paulista, Rua Dr. Bento Teobaldo Ferraz 271, 01140-070 São Paulo, SP, Brazil}

\author{Jamir Marino}
\affiliation{Department of Physics, The State University of New York at Buffalo, NY 14260, USA}

\date{\today}

\begin{abstract}
The Lindblad master equation has been a cornerstone of open quantum dynamics for decades. Yet, recent advances have revealed a growing number of platforms where its underlying assumptions break down. In this work, we extend the truncated Wigner approximation to systems coupled to non-Markovian environments, based on a generalized Langevin equation with memory integrals and correlated noise. The computational cost grows only polynomially with the number of system degrees of freedom, while the independent evolution of trajectories enables efficient parallelization on GPUs, providing a scalable approach to non-Markovian open quantum many-body dynamics. We apply the method to a number of case studies, ranging from open systems close to criticality and/or driven by time-dependent fields, to the combined effect of Markovian and non-Markovian dissipation in strongly coupled light-matter systems. 
We benchmark its predictions against exact solutions when available, finding agreement over a wide range of parameters where the conventional Lindblad description breaks down. Our method thus offers a versatile, scalable route to open quantum many-body dynamics beyond the Lindblad framework, with potential applications to trapped ions, multimode cavity QED, waveguide QED, and reservoir engineering beyond the Markovian limit.
\end{abstract}

\maketitle

\section{Introduction}
\label{sec:intro}
The Lindblad master equation is the workhorse for describing open quantum dynamics, from quantum optics to quantum simulation and quantum computing, encompassing certain non-equilibrium solid-state systems~\cite{BreuerPetruccione2002,GardinerZoller2004}. Its microscopic derivation relies on a clear separation of scales: the system must be weakly coupled to its environment, the environment must lose memory of the system on a timescale much shorter than the one over which the system evolves, and the relevant transition frequencies must be well separated on the scale of their linewidths. In practice, these conditions require that the spectral density of the bath and its thermal occupation are essentially constant over a linewidth around each transition frequency~\cite{Stefanini2026,deVega2017}. They are fulfilled to an excellent degree by systems of weakly interacting atoms radiating into free space at optical frequencies, which historically explains the remarkable success of the Lindblad equation in atomic, molecular and optical physics. As research into open quantum many-body dynamics has advanced, a growing number of systems have been found to lie beyond the validity of these assumptions. This has motivated the development of general computational frameworks that go beyond Lindblad descriptions and their underlying approximations.

A first class of examples involves reservoirs with a structured spectral density. An atom coupled to a cavity whose linewidth is comparable to, or smaller than, the light-matter coupling exchanges excitations coherently with the cavity mode, resulting in vacuum Rabi oscillations~\cite{Brune1996,Garraway1997}. Similarly, an atom whose transition lies close to the edge of a photonic band gap decays only partially, and a fraction of the excitation remains trapped in a polaritonic bound state~\cite{John1994,Kofman1994}. Retardation provides a further instance. When the time that photons take to propagate between two emitters is not negligible compared to their lifetime, the emitters interact through a retarded field~\cite{Sinha2020,Mukhopadhyay2026}.

A further regime in which standard Lindblad descriptions can fail arises at low temperatures and frequencies. The correlation functions of an Ohmic bath decay on a timescale set by the inverse temperature, whereas at zero temperature they decay only algebraically and the bath has no finite memory time~\cite{Caldeira1983,Weiss2012}. Low-frequency $1/f$ noise, which is ubiquitous in solid-state devices, can lead to non-exponential, approximately Gaussian decay of coherence under pure dephasing. Techniques such as spin echo and dynamical decoupling are effective in this setting because the noise remains correlated over times longer than the pulse spacing~\cite{Paladino2014,Viola1999}. A related situation arises near a continuous phase transition, where the frequency of the soft mode decreases toward zero and, close enough to the transition, becomes smaller than both its linewidth and the temperature. The critical behavior is then governed by the low-frequency form of the damping, as it is well known for Landau damping at magnetic quantum critical points in metals~\cite{Millis1993}. Low-frequency damping also affects superradiant transitions of atoms coupled to light in the presence of non-Markovian reservoirs~\cite{Nagy2015,Nagy2016,Lundgren2020}.

A third mechanism for the breakdown of Lindblad descriptions concerns the secular approximation, which relies on well-separated transition frequencies. It generally fails in many-body systems, and especially in driven ones, since the many-body level spacing decreases exponentially with the system size and a periodic drive folds all quasienergies into a single Floquet zone. Individual transitions can then no longer be resolved, and the secular (Floquet) Lindblad master equation loses its validity~\cite{Stefanini2026,Hone2009,Mori2023}.

These considerations are far from academic. In cavity QED with ultracold atoms, time crystals have been observed in cavities whose linewidth is comparable to the atomic recoil frequency~\cite{Kessler2021,Kongkhambut2022}, a regime in which the cavity field cannot be adiabatically eliminated. Even when the cavity is fast, deriving an effective description of the atoms alone is a subtle task, which has been at the center of a lively research debate over the last ten years~\cite{Damanet2019,Palacino2021,Hosseinabadi2024,Hosseinabadi2024_short,Jaeger2022,Jaeger2023,Schmit2026}. Solid-state platforms offer further examples~\cite{li2025solid}. Dense ensembles of color centers in diamond coupled to a microwave resonator display superradiant emission~\cite{Angerer2018} and, in the strong-coupling regime, non-Markovian dynamics~\cite{Putz2014}. Quantum annealers sweep up to two thousand superconducting flux qubits across a quantum critical point, with defect production crossing over from nearly isolated dynamics to behavior affected by the environment~\cite{Gardas2018,Bando2020,King2022}. Reverse-annealing experiments also reveal qualitative failures of weak-coupling master equations~\cite{Bando2022}. More generally, in correlated materials, electrons and spins are coupled to phonons, which form a structured bosonic bath. When the phonons are slow, their correlation function cannot be approximated by a delta function and a Lindblad description fails~\cite{Flannigan2022}. These examples call for methods to solve driven many-body systems in structured environments, a task that remains an open challenge at the interface of many active research fields.

Over the years, a variety of numerically exact methods have been developed to deal with environments with memory~\cite{deVega2017,Xu2026,Keeling2026}. In the hierarchical equations of motion~\cite{TanimuraKubo1989,Tanimura2020} and in pseudomode approaches~\cite{Garraway1997,Tamascelli2018,Lambert2019}, the bath is replaced by a set of auxiliary degrees of freedom, constructed from a decomposition of its correlation function into a sum of exponentials. Path-integral methods instead represent the influence functional of the bath as a tensor network~\cite{Makri1995a,Makri1995b,Strathearn2018,Jorgensen2019,Pollock2018,Cygorek2024}. The computational cost of these methods, however, generally increases with the dimension of the Hilbert space of the system and with the complexity of the memory kernel of the bath. In the hierarchical equations of motion, the number of auxiliary operators grows rapidly with the number of exponentials and with the depth of the hierarchy. For these equations in particular, baths with algebraically decaying correlations, such as an Ohmic bath at zero temperature, remain a formidable challenge. The obstacle to a flexible solver for non-Markovian open quantum dynamics is therefore not a lack of methods, but the fact that only a few of them scale to large many-body systems.

\looseness=-1 Semiclassical phase-space methods offer a complementary perspective. In the truncated Wigner approximation (TWA), quantum dynamics is approximated by an ensemble of classical trajectories, whose initial conditions are sampled from the Wigner function of the initial state. In this way, quantum fluctuations are taken into account to leading order in a semiclassical parameter, such as the inverse length of a spin or the inverse occupation of a bosonic mode~\cite{Steel1998,Sinatra2002,Blakie2008,Polkovnikov2010,Schachenmayer2015,Zhu2019,HH2025_nesting}. Since its computational cost scales only polynomially with the number of degrees of freedom, irrespective of the dimension of the Hilbert space, TWA has become a method of choice for the dynamics of large quantum many-body systems. Dissipation has been included in TWA starting from the Lindblad master equation, where each jump operator gives rise to a damping term and, in most formulations, to white noise in the classical equations of motion~\cite{Vicentini2018,Huber2021,Mink2022,Mink2023,Nagao2024,Hosseinabadi2025,Hartmann2026,Noel2026,Singh2022}. One way to incorporate memory effects into TWA is to simulate the system together with a discrete set of bosonic modes representing the bath. Examples include the phonon modes of an ion crystal~\cite{PineiroOrioli2017} and damped auxiliary modes representing a waveguide~\cite{Zhang2026}. However, the computational cost of this approach increases with the number of bath modes.

\subsection{Summary of results}
In this work, we develop a non-Markovian truncated Wigner approximation (NM-TWA), which avoids the cost of explicit bath modes and gives access to driven open quantum dynamics outside the range of validity of Lindblad descriptions. Our approach applies to any system coupled to a bath of harmonic modes through arbitrary system operators, as long as the coupling is linear in the bath operators. The bath is integrated out exactly, and the semiclassical approximation is subsequently applied to the system. Provided the semiclassical description remains valid, the approach can be applied to systems that combine time-dependent driving, structured baths with memory and strong interactions, also in regimes where rotating-wave approximations break down. It thereby offers a pathway toward a versatile solver for open quantum many-body dynamics.

The simplicity of our formulation lies in a generalized Langevin equation, in which the bath enters through a memory kernel, determined by its spectral density, and through colored noise, determined by the spectral density and the occupation of the bath modes. The computational cost of the method is thus controlled by the memory time of the bath, by the number of classical variables that describe the system, and by trajectory sampling, rather than by the dimension of the Hilbert space of the system or by the number of bath modes.

The resulting framework has several appealing features: (i) its cost increases about linearly with the number of system degrees of freedom for common or individual baths; (ii) the method takes the spectral density as a direct input, without the need to decompose the bath correlation function into exponentials or to introduce auxiliary modes; (iii) the bath is integrated out independently of the system Hamiltonian, which can therefore include arbitrary interactions and arbitrary time dependence from external drives; (iv) the bath can be in any stationary Gaussian state, whether equilibrium or non-equilibrium; (v) the method is user-friendly: the semiclassical non-Markovian Langevin equations can be constructed through a sequence of standardized steps, and the independent stochastic trajectories can be simulated efficiently in parallel on graphics processing units (GPUs).

We benchmark NM-TWA on two collective models, the Dicke model of light-matter interaction and the Lipkin--Meshkov--Glick model of Ising spins coupled all to all. Each test is designed to probe one of the mechanisms for Lindblad breakdown discussed above. Although these models are collective, the same equations would apply to spins that are coupled to individual baths, at a cost that is linear in their number (cf.\ \cref{app:cost}). We are also developing a library, twax~\cite{twaxrepo}, in which arbitrary system degrees of freedom, environments, and system-bath couplings can be coded in a straightforward manner by first-time users.

\subsubsection{Structure of the manuscript}
We introduce the method in \cref{sec:method}, where we also recover the TWA for Lindblad dissipation as a limit. In \cref{sec:dicke_cavity}, we consider the Dicke model subject to memoryless photon loss, described by a Lindblad jump operator. Although this loss is Markovian, integrating out the cavity yields an atom-only description of dynamics with memory, since the cavity acts as a structured environment whose correlations can decay more slowly than the characteristic timescales of the atomic dynamics. An exact hybrid quantum-classical approach has previously been applied to this problem below the superradiant transition~\cite{Kamar2025}. We show that NM-TWA captures the dynamics across the transition, providing a foundation for further studies of atom-only descriptions of cavity QED that are nonperturbative in retarded photon-mediated interactions.

In \cref{sec:dicke_spinbath} we couple the atoms of the Dicke model to a sub-Ohmic bath and study the vicinity of the superradiant transition, where the soft mode probes the bath at vanishing frequency. This is a typical scenario where the Lindblad approximation breaks down, and a valuable starting point for forthcoming studies of critical phenomena in structured environments. NM-TWA correctly reproduces the photon number near the transition. The divergence of this number is governed by a critical exponent that depends on the low-frequency spectral density of the bath, as found in previous work based on approximations for large atom numbers~\cite{Nagy2015,Nagy2016,Lundgren2020}.

In \cref{sec:thermalization} we show that our method can capture quantum thermalization of a system coupled to a structured equilibrium bath. Lindblad dynamics cannot fully describe this process, since it probes the bath only at the transition frequencies of the system itself~\cite{Fazio2025,Stefanini2026}. We demonstrate thermalization by computing the fluctuation--dissipation ratio through the response and correlations of the Dicke model coupled to a non-Markovian bath. This showcases the flexibility of our method in capturing unequal-time correlation functions of open quantum dynamics beyond the Lindblad formalism.

Finally, in \cref{sec:lmg} we consider the Lipkin--Meshkov--Glick model in a driven transverse field, coupled to an Ohmic bath, in order to illustrate how the formalism can straightforwardly include time-dependent fields. There, NM-TWA and the Redfield equation, a standard weak-coupling master equation, both follow the solution of the hierarchical equations of motion. For this collective model, the cost of NM-TWA does not grow with the number of spins.

\begin{figure*}[tbp]
  \includegraphics[width=\textwidth]{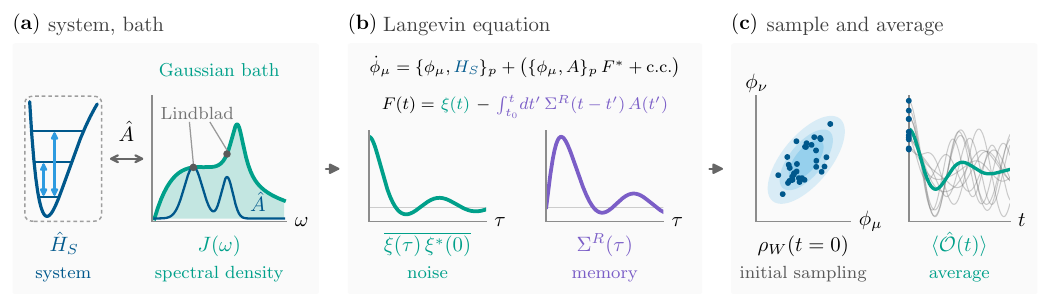}
  \caption{Construction of the non-Markovian truncated Wigner approximation. (a) A system with Hamiltonian $\hat H_S$, drawn as a potential well with its lowest energy levels, couples through the operator $\hat A$ to a bath in a Gaussian state with spectral density $J(\omega)$. The blue curve shows the spectrum of the transitions that $\hat A$ induces (blue arrows). The Lindblad limit evaluates $J(\omega)$ only at the line centers (dots), which requires $J(\omega)$ to be flat across each line. (b) Integrating out the bath and treating the system semiclassically yields a generalized Langevin equation for each   phase-space variable $\phi_\mu$. Here $\{\cdot,\cdot\}_p$ is the Poisson bracket that replaces the commutator, c.c.\ denotes the complex conjugate. The force $F$ is the sum of a noise $\xi$ (green) and a memory integral over the values of $A$ since the initial time $t_0$ (purple). The noise correlation  depends on $J(\omega)$ and on the state of the bath, whereas the memory kernel $\Sigma^R$ is set by $J(\omega)$ alone.   (c) Initial conditions (dots) are sampled from the Wigner function $\rho_W(t=0)$ of the initial state, shown here projected onto two of the phase-space variables ($\phi_\mu$ and $\phi_\nu$ in the cartoon). Each trajectory evolves under its own noise realization;   the   plot on the right shows an observable $\mathcal O_W$ along each trajectory (gray), starting from its sampled initial value (dots). The average over initial conditions and noise realizations (green) approximates the expectation value $\langle\hat{\mathcal O}(t)\rangle$.}
  \label{fig:protocol}
\end{figure*}

\section{Method overview}
\label{sec:method}
In TWA, the quantum state is represented by its Wigner function. The Heisenberg equations are replaced by classical equations of motion, with quantum fluctuations entering through the distribution of initial conditions~\cite{Polkovnikov2010,Schachenmayer2015}. In Lindblad TWA~\cite{Carusotto2013,Huber2021,Mink2022,Hosseinabadi2025}, each dissipation channel contributes damping and noise terms to these equations. The damping is local in time, and the noise is temporally uncorrelated. The coupling to the environment is described by a set of rates determined by the environmental excitation spectrum near the transition frequencies of the system~\cite{BreuerPetruccione2002,GardinerZoller2004,Stefanini2026}. This description relies on well-defined transition frequencies and an environment spectrum that is approximately flat around them, corresponding to bath correlations decaying much faster than the system evolves. These assumptions can fail when bath correlations persist on timescales comparable to or longer than those of the system, or when the transition frequencies vary in time.

\looseness=-1 NM-TWA, by contrast, keeps the memory of the bath. Starting from the Hamiltonian of the system and bath, it integrates out the latter exactly~\cite{Caldeira1983,Weiss2012} and then applies the TWA truncation to the resulting dynamics of the system. The coupling between the system and the bath is included to all orders in this integration. The interactions that the bath induces within the system are contained in the memory terms and, like those in the system Hamiltonian, are then treated semiclassically. The influence of the bath is characterized by its spectral density and by the population of its modes. The spectral density alone determines the memory terms, which include both coherent and dissipative effects of the bath on the system. The noise depends on the spectral density and on the mode populations, and is generally correlated in time. Together, the memory and noise terms enter a set of generalized Langevin equations for the system variables [\cref{fig:protocol}(b)]. In \cref{sec:protocol}, we introduce these equations and discuss their physical interpretation, leaving the technical derivation to \cref{app:A}. In \cref{sec:lindblad}, we show that, for a transition at a well-defined frequency, the formulation simplifies to the TWA for Lindblad dissipation~\cite{Hosseinabadi2025}.

\subsection{Recipe for non-Markovian truncated Wigner dynamics}
\label{sec:protocol}
We consider a system coupled to a bath of harmonic oscillators~\cite{Caldeira1983,Leggett1987,Weiss2012} [\cref{fig:protocol}(a)], described by the Hamiltonian
\begin{equation}
  \hat H = \hat H_S
  + \sum_{n,k}\big(\lambda_{nk}\,\hat A_n\,\hat b_k^\dagger + \mathrm{h.c.}\big)
  + \sum_k \omega_k \hat b_k^\dagger \hat b_k ,
  \label{eq:H_general}
\end{equation}
where $\hat H_S$ is the system Hamiltonian and $\hat b_k$ is the annihilation operator of a bath mode with frequency $\omega_k$. Each bath mode couples to the system operator $\hat A_n$ with strength $\lambda_{nk}$. The coupling is linear in the bath operators, while the $\hat A_n$ can be arbitrary system operators, such as spin components or the creation and annihilation operators of a bosonic mode. Throughout this paper, we set $\hbar=k_B=1$.

\emph{Dynamics.} Once the bath is integrated out, the system is treated semiclassically, as in TWA. Its operators, such as the quadratures of a bosonic mode or the components of a spin, are replaced by classical phase-space variables $\phi_\mu$, where $\mu$ labels the semiclassical degrees of freedom~\cite{Polkovnikov2010,Hosseinabadi2025}. System operators, such as $\hat H_S$, $\hat A_n$, and an observable $\hat{\mathcal O}$, are mapped to corresponding functions of these variables, denoted by $H_S(\phi)$, $A_n(\phi)$, and $\mathcal O_W(\phi)$. Commutators are replaced by classical Poisson brackets, $-i[\hat O_1,\hat O_2]\to\{O_1,O_2\}_p$ (see, for instance, Ref.~\cite{Polkovnikov2010}). For example, for spin variables, we have $\{S^\alpha,S^\beta\}_p=\epsilon_{\alpha\beta\gamma}S^\gamma$. The bath acts on the system through dynamical forces $F_n(t)$, whose expression is given below, and which depend on the history of the system itself. These forces enter the effective Hamiltonian
\begin{equation}\label{eq:Heff}
  H_{\rm eff}(t) = H_S + \sum_n\big(A_n F_n^*(t) + A_n^* F_n(t)\big) .
\end{equation}
The classical variables then obey~\cite{Polkovnikov2010}
\begin{equation}\label{eq:semiclassical_eom}
 \begin{split}
 \frac{d\phi_{\mu}}{dt}
 &=\{\phi_\mu,H_{\rm eff}\}_p\\
 &=\left\{\phi_{\mu},H_S\right\}_p
 + \sum_n\Big(\{\phi_\mu,A_n\}_p\,F_n^*
 + \{\phi_\mu,A_n^*\}_p\,F_n\Big).
 \end{split}
\end{equation}
The force $F_n$ in \cref{eq:semiclassical_eom} has two contributions
\begin{equation}\label{eq:force}
 F_n(t)=\xi_n(t)-\sum_m\int_{t_0}^{t}dt'\,\Sigma^R_{nm}(t-t')\,A_m(t') ,
\end{equation}
where $t_0$ is the initial time of the dynamics. For $t<t_0$ the system is decoupled from the bath. The first term, $\xi_n(t)$, is Gaussian noise induced by the environment. The second is a memory term, which relates the force acting on the system to its past evolution. Defining $\hat B_n=\sum_k\lambda_{nk}^*\hat b_k$, we write the memory kernel and noise correlations as
\begin{align}
 \Sigma^R_{nm}(\tau) &= i\,\theta(\tau)\,\big\langle[\hat B_n(\tau),\hat B_m^\dagger(0)]\big\rangle ,
 \label{eq:sigmaR_comm}\\
 \overline{\xi_n(t)\,\xi_m^*(t')} &= \tfrac12\big\langle\{\hat B_n(t-t'),\hat B_m^\dagger(0)\}\big\rangle ,
 \label{eq:noise_corr}
\end{align}
where the operators evolve under the bath Hamiltonian alone. Here, $\theta(\tau)$ is the step function, $\{\hat{A},\hat{B}\}=\hat{A}\hat{B}+\hat{B}\hat{A}$ denotes the anticommutator, and the overline denotes the average over noise realizations. The averages $\overline{\xi}_n$ and $\overline{\xi_n\xi_m}$ vanish. The kernel vanishes for $\tau<0$, ensuring that the force at time $t$ depends only on the past history of the system. \Cref{eq:semiclassical_eom,eq:force} are the central equations of NM-TWA. The bath enters them only through the two correlation functions in \cref{eq:sigmaR_comm,eq:noise_corr}, which describe its response and fluctuations. In the following, we relate the two correlation functions to the spectral density and the state of a harmonic bath.

\emph{Memory.} For the harmonic bath of \cref{eq:H_general}, \cref{eq:sigmaR_comm} gives
\begin{equation}\label{eq:sigmaR_main}
  \Sigma^R_{nm}(\tau) = i\!\int_0^\infty\!\! d\omega\,
  J_{nm}(\omega)\,e^{-i\omega\tau}, \qquad \tau>0 ,
\end{equation}
where
\begin{equation}
  J_{nm}(\omega)=\sum_k \lambda_{nk}^*\lambda_{mk}\,\delta(\omega-\omega_k)
\end{equation}
is the bath spectral density, which describes the density of modes at frequency $\omega$ weighted by their couplings to the system~\cite{BreuerPetruccione2002}. The importance of memory effects depends on the behavior of $J_{nm}(\omega)$ near the frequencies at which the variables $A_m(t)$ oscillate. A slowly varying spectral density is associated with short memory, whereas sharp features, such as a narrow resonance or a power-law edge at low frequencies, can enhance memory effects~\cite{deVega2017}. For example, a spectral density that grows as $\omega^s$ at low frequency gives rise to a kernel that decays at long times as $\tau^{-(1+s)}$, without a characteristic timescale~\cite{Stefanini2026}.

\emph{Noise.} In general, the symmetrized correlation functions in \cref{eq:noise_corr} are not fixed by the memory kernel alone, since they also depend on the state of the bath~\cite{Kamenev2011}. At thermal equilibrium, however, the fluctuation--dissipation relation (FDR)~\cite{Weiss2012,Kamenev2011} gives
\begin{equation}\label{eq:sigmaK_main}
  \overline{\xi_n(t)\,\xi_m^*(t')}=\tfrac12\int_0^\infty\! d\omega\,
  J_{nm}(\omega)\coth\frac{\omega}{2T}\,e^{-i\omega(t-t')},
\end{equation}
where $T$ is the temperature of the environment. The factor $\coth(\omega/2T)$ reflects the quantum form of the FDR and reduces to $2T/\omega$ in the classical limit, whereas it tends to one as $T\to0$. The noise therefore includes the zero-point fluctuations of the bath~\cite{Dammak2009,Anders2022}, incorporating their effects into TWA dynamics.

\emph{Initial state.} Initial conditions are sampled from the Wigner function~$\rho_W$ of the initial state of the system~\cite{Polkovnikov2010} [\cref{fig:protocol}(c)] and each trajectory evolves under different  environmental noise realizations.

\emph{Recipe.} In summary, the method consists of four steps.
\begin{enumerate}
    \item Evaluate the Poisson brackets in \cref{eq:semiclassical_eom} for the classical degrees of freedom.

    \item Compute the memory kernel from \cref{eq:sigmaR_main} and the noise correlations from \cref{eq:noise_corr}, which reduce to \cref{eq:sigmaK_main} for a bath at thermal equilibrium.

    \item Assemble the generalized Langevin equations, \cref{eq:semiclassical_eom,eq:force}. For spins one-half, a correction is required, as discussed in \cref{sec:dicke_cavity}.

    \item Draw $N_{\rm tr}$ initial conditions $\phi^{(r)}(t_0)$, $r=1,\dots,N_{\rm tr}$, from $\rho_W$. Integrate \cref{eq:semiclassical_eom,eq:force} for each realization of the initial state and the noise, as described in \cref{app:integration}. When applicable, the memory terms can be truncated at a cutoff time $\tau_{\rm mem}$ chosen such that increasing it no longer affects the results. Observables are then averaged over both the noise and the initial conditions [\cref{fig:protocol}(c)],
    \begin{equation}\label{eq:avg}
      \langle\hat{\mathcal{O}}(t)\rangle \simeq \frac{1}{N_{\rm tr}}
      \sum_{r=1}^{N_{\rm tr}}\mathcal{O}_W\big(\phi^{(r)}(t)\big) .
    \end{equation}
    Since the environmental noise is independent of the initial condition, both averages can be evaluated in a single sum, with one noise realization for each initial condition~\cite{Hosseinabadi2025}.
\end{enumerate}

\subsection{Lindblad limit}
\label{sec:lindblad}
The Lindblad limit of \cref{eq:semiclassical_eom,eq:force} can be obtained in the weak-coupling regime when the   operator $\hat A$ rotates at a single frequency $\omega_A$, or  when $\hat A$ induces transitions at several well-separated frequencies. Examples of such operators include the lowering operator of a two-level atom or the annihilation operator of a   harmonic mode~\cite{BreuerPetruccione2002,GardinerZoller2004,Stefanini2026}. This condition naturally fails, for example, when $\hat A$ creates a superposition of collective modes with closely spaced frequencies, such as spin waves. When it holds, over the correlation time of the bath we have $A(t')\simeq A(t)\,e^{i\omega_A(t-t')}$. At times long after $t_0$, the memory integral in \cref{eq:force} becomes $\tilde\Sigma^R(\omega_A)\,A(t)$, where $\tilde\Sigma^R(\omega)=\int_0^\infty d\tau\,e^{i\omega\tau}\,\Sigma^R(\tau)$ is the frequency-domain kernel. From \cref{eq:sigmaR_main}, we obtain
\begin{equation}\label{eq:sigmaR_omega}
  \tilde\Sigma^R(\omega_A)=\delta\omega_A+\tfrac{i}{2}\,\Gamma,
  \qquad
  \Gamma=2\pi J(\omega_A) ,
\end{equation}
where $\Gamma$ is the zero-temperature decay rate given by Fermi's golden rule~\cite{GardinerZoller2004}, and $-\delta\omega_A$ is a frequency shift conventionally absorbed into $H_S$. The memory contribution thus reduces to damping at rate $\Gamma/2$. We note that with our sign convention, the positive imaginary part of $\tilde\Sigma^R$ corresponds to damping.

The approximation for $A(t')$ is valid when the transition linewidth is small compared with $\omega_A$, so that $A$ completes many oscillations before decaying, and when $J(\omega)$ varies little over this linewidth around $\omega_A$ [\cref{fig:protocol}(a)]. If $J(\omega)\coth(\omega/2T)$ also varies little over the same range, \cref{eq:sigmaK_main} yields noise that is delta-correlated in time in the frame rotating at $\omega_A$,
\begin{equation}
  \overline{\xi(t)\,\xi^*(t')} =
  \frac{\Gamma}{2}\coth\left(\frac{\omega_A}{2T}\right)\delta(t-t') ,
\end{equation}
where $\coth(\omega_A/2T)=2n_B(\omega_A)+1$ and $n_B(\omega)=(e^{\omega/T}-1)^{-1}$ is the thermal occupation. These damping and noise terms are those assigned by Lindblad TWA~\cite{Carusotto2013,Huber2021,Mink2022,Hosseinabadi2025} to a loss operator $\sqrt{\gamma_\downarrow}\,\hat A$ and to a pump operator $\sqrt{\gamma_\uparrow}\,\hat A^\dagger$, with $\gamma_\downarrow=\Gamma[n_B(\omega_A)+1]$ and $\gamma_\uparrow=\Gamma n_B(\omega_A)$~\cite{BreuerPetruccione2002}. Their ratio, $\gamma_\uparrow/\gamma_\downarrow=e^{-\omega_A/T}$, expresses detailed balance in the bath.

\section{Results}
\label{sec:results}
In this section we apply NM-TWA to four problems. In \cref{sec:dicke_cavity} we consider the Dicke model, in which a cavity that loses photons through a Markovian channel acts on the atoms as a non-Markovian bath, and compare our results with   exact solutions. In \cref{sec:dicke}, we couple the atoms of the Dicke model to non-Markovian environments, and discuss both their effect near the superradiant transition and the relaxation of the system to a thermal state. Finally, in \cref{sec:lmg} we drive the Lipkin--Meshkov--Glick model across its critical point, with its collective spin coupled weakly to an Ohmic environment. We compare NM-TWA with the Redfield and Lindblad equations written in the basis of Floquet states and with the solution of the hierarchical equations of motion.

\subsection{Dicke model with Markovian cavity loss}
\label{sec:dicke_cavity}
\emph{Model.} We consider $N$ two-level atoms collectively coupled to a single cavity mode, described by the Hamiltonian~\cite{Kirton2019}
\begin{equation}
  \hat H_{\rm D} = \omega_0\,\hat a^\dagger \hat a + \omega_z\,\hat S^z
      + \frac{g}{\sqrt N}\,(\hat a + \hat a^\dagger)\,\hat S^x ,
  \label{eq:H}
\end{equation}
where $\hat a$ annihilates a cavity photon and $\hat S^\mu=\sum_i\hat\sigma_i^\mu/2$ are the collective spin operators constructed from the Pauli operators $\hat\sigma_i^\mu$ with $\mu=x,y,z$, and $\hat\sigma^\mu=2\hat S^\mu/N$ is the polarization per atom. The parameters $\omega_0$ and $\omega_z$ are the cavity and atomic frequencies, respectively, and $g$ is the effective light-matter coupling. Photons are lost from the cavity through the Lindblad jump operator $\hat L_a=\sqrt{2\kappa}\,\hat a$~\cite{GardinerZoller2004}. We call this memoryless photon loss, to distinguish it from the loss of photons into a bath with memory, which NM-TWA can also describe but which we do not consider in this paper (see Sec.~\ref{sec:dicke} for analogous results for spins). Although the loss is memoryless, the cavity response persists over its decay time $1/\kappa$. Consequently, integrating out the lossy cavity yields an environment with memory for the atoms~\cite{Tamascelli2018}.

\emph{Equations of motion.} The atoms couple to the cavity through $A=S^x$. Setting $\phi_\mu=S^\mu$ in \cref{eq:semiclassical_eom} gives
\begin{equation}
  \dot{\mathbf S} =
  \Big(\frac{g}{\sqrt N}\,F_{\rm cav}(t),\; 0,\; \omega_z\Big)
  \times \mathbf S .
  \label{eq:eom}
\end{equation}
The force $F_{\rm cav}$ is the classical counterpart of the cavity quadrature $\hat a+\hat a^\dagger$ acting on the atoms. Since $S^x$ is real, the force of \cref{eq:force} enters \cref{eq:Heff} only through $2\,\mathrm{Re}\,F=(g/\sqrt N)\,F_{\rm cav}$, with the real kernel $2\,\mathrm{Re}\,\Sigma^R$ [\cref{eq:herm_kernels}]. With $t_0=0$, this gives
\begin{equation}
  F_{\rm cav}(t) = \xi_{\rm cav}(t)
  - \frac{g}{\sqrt N}\int_0^t\! d\tau\;
    \Sigma^R_{\rm cav}(\tau)\, S^x(t-\tau),
  \label{eq:elim}
\end{equation}
where the memory kernel
\begin{equation}
  \Sigma^R_{\rm cav}(\tau) = 2\,e^{-\kappa\tau}\sin(\omega_0\tau),
  \label{eq:cavkernel}
\end{equation}
is the response of an oscillator of frequency $\omega_0$ damped at rate $\kappa$. It corresponds to the spectral density of a damped cavity mode~\cite{GardinerZoller2004},
\begin{equation}
  J_{\rm cav}(\omega) = \frac{4\kappa\,\omega_0\,\omega/\pi}
    {(\omega_0^2+\kappa^2-\omega^2)^2+4\kappa^2\omega^2},
  \label{eq:Jcav}
\end{equation}
which has a peak with a width set by $\kappa$ near the cavity frequency. In this section we take $\kappa=\omega_0$ and couplings $g$ up to $2\omega_0$. When $g$ is comparable to or larger than $\kappa$, the atoms exchange energy with the cavity on a timescale comparable with the decay time of its memory. In this regime, the cavity cannot be integrated out within a Lindblad description (\cref{sec:lindblad}). The noise correlation is
\begin{equation}
  \overline{\xi_{\rm cav}(t)\,\xi_{\rm cav}(t')}
  = e^{-\kappa|t-t'|}\cos\!\big(\omega_0(t-t')\big),
  \label{eq:cavnoise}
\end{equation}
as follows from \cref{eq:noise_corr} (\cref{app:cavity}). Because the photon loss is memoryless, this noise does not satisfy the FDR in \cref{eq:sigmaK_main}. If the photons were instead lost into a thermal bath with memory, the relation would hold once the cavity has reached equilibrium with that bath. We therefore leave memoryless photon loss out when we study thermalization in \cref{sec:thermalization}.

\emph{Initial state.} For $N>1$, we sample $S^y$ and $S^z$ of the initial spin coherent state along $x$ from the Gaussian distribution $P(S^y,S^z)\propto\exp\{-2[(S^y)^2+(S^z)^2]/N\}$~\cite{Polkovnikov2010}. For a single atom, we instead use discrete sampling, with each transverse component of $2\mathbf S$ taking the values $\pm1$ with equal probability~\cite{Schachenmayer2015}.

\emph{Results.} As an exact reference, we solve the Lindblad master equation for the atoms and the cavity in the permutation-symmetric sector, truncating the photon Hilbert space at a photon number beyond which the results are not affected~\cite{Johansson2013}. We compare NM-TWA with this solution on both sides of the superradiant transition, which occurs at~\cite{Kirton2019}
\begin{equation}
  g_c=\sqrt{\frac{(\omega_0^2+\kappa^2)\,\omega_z}{\omega_0}} .
  \label{eq:gc}
\end{equation}

\begin{figure}[tbp]
  \includegraphics[width=\columnwidth]{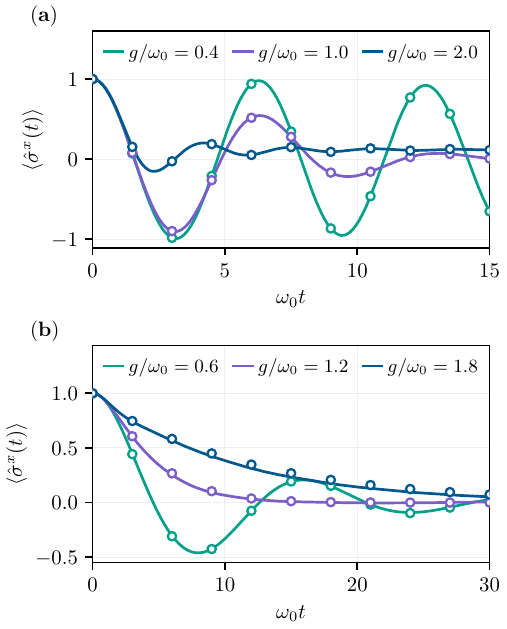}
  \caption{Dynamics of $\langle\hat\sigma^x\rangle$ from NM-TWA with the cavity integrated out (solid lines) and from the exact solution of the Lindblad master equation (open circles of the same color), for different couplings $g$. (a)~$N=30$ atoms at $\omega_z=\omega_0$. (b)~A single atom at $\omega_z=0.4\,\omega_0$, with discrete sampling of the initial state and the star-product correction.}
  \label{fig:rabi}
\end{figure}

For $N=30$, NM-TWA agrees with the exact solution below and above $g_c$, as shown in \cref{fig:rabi}(a). Above $g_c$, the trajectories settle with nearly equal probability into one of two superradiant states with opposite signs of $\sigma^x$, so that $\langle\hat\sigma^x\rangle$ decays to a small value. The excellent agreement originates from the large number of atoms, as the quantum corrections to the classical equations of motion neglected by TWA are governed by the inverse spin length, which is $2/N$ in this case~\cite{Polkovnikov2003,Polkovnikov2010}.

For a single atom the model reduces to the quantum Rabi model, and we add to NM-TWA the star-product correction described below~\cite{Noel2026,Hartmann2026}. NM-TWA then agrees well with the exact solution at the two smaller couplings, as shown in \cref{fig:rabi}(b). At the strongest coupling it still captures the decay of the polarization, with reduced accuracy, consistent with a correction of second order in the coupling.

The star-product correction is needed because the classical memory term makes a spin one-half precess in a way that its quantum counterpart does not. To understand the origin of this spurious precession, consider the memory term in \cref{eq:elim}, through which the force rotates the spin about the $x$ axis at a rate determined by $S^x$ at earlier times. For delay times $\tau$ short compared with the precession period $2\pi/\omega_z$, $S^x(t-\tau)$ remains close to $S^x(t)$, and the memory term acts as a Hamiltonian proportional to $(S^x)^2$. For a spin one-half, the operator $(\hat S^x)^2=\mathbb{I}/4$ is constant and generates no dynamics. Its classical counterpart is not constant and causes the spin to precess about the $x$ axis at a rate proportional to $S^x$, which varies between trajectories. This spurious precession arises from replacing the operator product with a classical product of spin components.

The star-product correction counteracts this spurious precession. It restores, at second order in the coupling, the property of a spin one-half that the classical product loses, namely that the symmetrized product of two Pauli operators is a number, $\tfrac12\{\hat\sigma^\mu,\hat\sigma^\nu\}=\delta^{\mu\nu}$. It is named after the rule that maps operator products to their phase-space counterparts~\cite{Hartmann2026,Noel2026}. The correction has two parts. On each trajectory, the first part subtracts from the memory term the component of $S^x(t-\tau)$ that is proportional to $S^x(t)$ under free precession [\cref{eq:spin_repair}]. This component acts as $(S^x)^2$, so its subtraction removes the leading contribution to the spurious precession. The second part acts on the ensemble. With the discrete sampling of the initial state, the averages of $S^\mu S^\nu$ over the trajectories equal $\delta^{\mu\nu}/4$. The memory term changes these averages, so after each time step the trajectories that are propagated together are shifted on the spin sphere by the smallest displacement that restores the averages and leaves the mean spin unchanged. For a memoryless bath, Ref.~\cite{Noel2026} instead keeps the terms that the classical product drops, as a modified drift and noise of the spin. The correction brings NM-TWA closer to the exact solution as shown in \cref{app:cavity}.

For large $N$, no correction is needed. The operator $(\hat S^x)^2$ is no longer constant for $N>1$ atoms, and the precession it generates is part of the exact dynamics. Its classical counterpart differs from the star product by terms of relative order $1/N$, which limit the accuracy for a few atoms and are small for large collective spins, as in \cref{fig:rabi}(a).

These results show that NM-TWA captures the polarization dynamics of many atoms on both sides of the superradiant transition. With the cavity integrated out, the atoms are a system in a bath with memory, which NM-TWA treats directly. This is also what makes the first part of the star-product correction possible, since it acts on the memory term. If the cavity is instead propagated together with the atoms, its field retains the history of $S^x$ and produces the same spurious precession, but there is no memory term to which the correction could be applied. This approach is Lindblad TWA applied to \cref{eq:H} with memoryless photon loss, for which different formulations yield identical equations~\cite{Huber2022,Mink2022,Hosseinabadi2025}, and it gives the same dynamics as NM-TWA without the correction. For a single atom, at the couplings shown in \cref{app:cavity}, NM-TWA with the star-product correction is therefore more accurate than a direct application of Lindblad TWA to both photon and spin dynamics simultaneously.

\subsection{Dicke model with non-Markovian baths}
\label{sec:dicke}
In this section, we consider the Dicke model coupled explicitly to non-Markovian environments. In \cref{sec:dicke_spinbath}, we couple the atoms collectively to a sub-Ohmic bath and study how the low-frequency distribution of bath modes affects the growth of the cavity population near the superradiant phase transition. In \cref{sec:thermalization}, we investigate the thermalization of both the atomic and cavity sectors when the atoms are coupled to a thermal bath.

\subsubsection{Sub-Ohmic bath near the superradiant transition}
\label{sec:dicke_spinbath}
\emph{Model.} We keep the memoryless photon loss of \cref{sec:dicke_cavity} and couple the atoms of the Dicke model $\hat H_{\rm D}$ in \cref{eq:H} to a bath. The Hamiltonian reads
\begin{equation}
  \hat H_{\gamma} = \hat H_{\rm D}
    + \Big(\frac{\hat S^-}{\sqrt N}\sum_k \lambda_k \hat b_k^\dagger
    + \mathrm{h.c.}\Big)
    + \sum_k \omega_k \hat b_k^\dagger \hat b_k ,
  \label{eq:Hg}
\end{equation}
where $\hat S^\pm=\hat S^x\pm i\hat S^y$. We take the spectral density to be
\begin{equation}
  J_{\gamma}(\omega) = \sum_k|\lambda_k|^2\delta(\omega-\omega_k)
    = \gamma\,\frac{\omega_z^{1-s}\,\omega^s}{1 + (\omega/\omega_c)^2},
  \label{eq:J}
\end{equation}
where $\gamma$ is a dimensionless coupling defined relative to the atomic frequency $\omega_z$, and $\omega_c$ is the cutoff frequency. The exponent $s$ characterizes the low-frequency behavior of the spectral density and, in turn, the long-time decay of the memory. The bath is sub-Ohmic for $s<1$, Ohmic for $s=1$, and super-Ohmic for $s>1$~\cite{Leggett1987}. With the cutoff factor $1/[1+(\omega/\omega_c)^2]$, the integral $\int_0^\infty d\omega\,J_\gamma(\omega)$ and hence the memory kernel at $\tau\to0$ are finite only for $s<1$. We therefore truncate all frequency integrals at a hard cutoff $\omega_{\max}$ (\cref{app:integration}) for every $s$, also in the exact solution introduced below.

\emph{Equations of motion.} The cavity and atoms are coupled to separate environments. The cavity undergoes memoryless photon loss, while the atomic bath has a long memory. We treat the photon loss using Lindblad TWA~\cite{Carusotto2013,Huber2021,Mink2022,Hosseinabadi2025} and the atomic bath using the procedure of \cref{sec:protocol}. Since the photon number is the observable of interest, we propagate the cavity together with the atoms. The cavity is represented by a classical amplitude $a$ with $\{a,a^*\}_p=-i$, which obeys
\begin{equation}
  \dot a = -(i\omega_0+\kappa)\,a - i \tfrac{g}{\sqrt N} S^x
  + \xi_{\rm loss}(t) ,
  \label{eq:eomcavopen}
\end{equation}
where $\xi_{\rm loss}$ is the white vacuum noise of the Lindblad limit (\cref{sec:lindblad}), with $\overline{\xi_{\rm loss}(t)\,\xi_{\rm loss}^*(t')}=\kappa\,\delta(t-t')$. The spin obeys
\begin{equation}
  \dot{\mathbf S} = \Big(
  \tfrac{2g}{\sqrt N}\,\mathrm{Re}\,a
  + \tfrac{2}{\sqrt N}\mathrm{Re}\,F_\gamma,\;
  -\tfrac{2}{\sqrt N}\mathrm{Im}\,F_\gamma,\;
  \omega_z \Big) \times \mathbf S ,
  \label{eq:eom2}
\end{equation}
where $F_\gamma$ is the force exerted by the bath coupled to the atoms through $A=S^-/\sqrt N$:
\begin{align}
  F_\gamma(t) ={}& \xi_{\gamma}(t)
       - \int_0^t\! d\tau\; \Sigma^R_{\gamma}(\tau)\,
         \frac{S^-(t-\tau)}{\sqrt N} \nonumber\\
     &+ \tilde\Sigma^R_{\gamma}(0)\, \frac{S^-(t)}{\sqrt N} .
  \label{eq:spinbath}
\end{align}
The memory kernel $\Sigma^R_\gamma$ follows from $J_\gamma$ through \cref{eq:sigmaR_main}. The bath is initially in a thermal state at temperature $T$, and its noise $\xi_\gamma$ obeys \cref{eq:sigmaK_main}. The last term in \cref{eq:spinbath} arises from the counterterm $\tilde\Sigma^R_\gamma(0)\,\hat S^+\hat S^-/N$, which we add to \cref{eq:Hg} to keep the critical coupling at the value in \cref{eq:gc}~\cite{Nagy2015,Nagy2016,Lundgren2020}. It cancels the static part of the memory integral, $\tilde\Sigma^R_{\gamma}(0)=\int_0^\infty d\omega\,J_{\gamma}(\omega)/\omega$, which is the zero-frequency value of the frequency-domain kernel introduced in \cref{sec:lindblad}.

\looseness=-1 \emph{Results.} We approach the critical point from the normal phase, $g<g_c$, and characterize the effects of memoryless photon loss and the atomic bath through the steady-state photon number, which in NM-TWA is the average of $|a|^2-\tfrac12$. In the thermodynamic limit, the photon number diverges at the transition as $\langle\hat a^\dagger\hat a\rangle\sim\delta^{-\nu}$, where $\delta=1-g/g_c>0$. The critical exponent $\nu$ depends on both the low-frequency behavior of the spectral density and the temperature of the bath~\cite{Nagy2015,Nagy2016,Lundgren2020}. For $N\to\infty$, the Holstein--Primakoff expansion~\cite{EmaryBrandes2003} around the polarized spin state yields linear Langevin equations that are exact in the normal phase. Their steady state gives the photon number as an integral over frequency, which we evaluate numerically and compare with NM-TWA.

\begin{figure}[tbp]
  \includegraphics[width=\columnwidth]{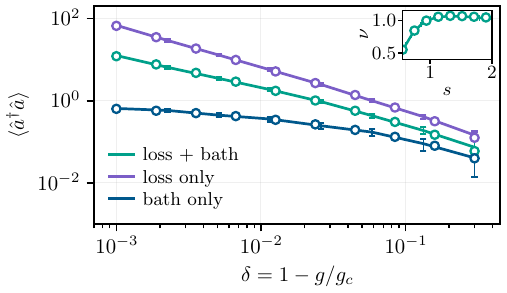}
  \caption{Steady-state photon number in the normal phase against $\delta=1-g/g_c$, from NM-TWA at $N=10^{8}$ (lines, with standard-error bars) and from the exact solution for $N\to\infty$ (open circles of the same color), all at $T=0$, for memoryless photon loss and atomic bath ($\kappa=0.5\,\omega_z$, $\gamma=0.1$), photon loss only ($\kappa=0.5\,\omega_z$, $\gamma=0$) and atomic bath only ($\gamma=0.1$, with a negligible $\kappa=10^{-4}\omega_z$). The inset shows the effective exponent $\nu$ fitted to the photon number over $2\times10^{-3}\le\delta\le2\times10^{-2}$ as a function of $s$, for photon loss and atomic bath, from NM-TWA (line) and the exact solution (open circles). Here $\omega_0=2\,\omega_z$, $\omega_c=2\,\omega_z$, and $s=0.7$ in the main panel.}
  \label{fig:exponents}
\end{figure}

\Cref{fig:exponents} shows the steady-state photon number at $T=0$ for memoryless photon loss alone, the atomic bath alone, and the two together. As the restoring force on the soft mode vanishes for $\delta\to0$, the photon number is determined by the low-frequency noise and damping acting on that mode; the exponent depends on the environment~\cite{Nagy2015,Nagy2016,Lundgren2020}. With photon loss alone, the asymptotic exponent is $\nu=1$. When a sub-Ohmic atomic bath is added, it dominates the damping at low frequencies, while the photon loss still provides the noise. This lowers the photon number and gives $\nu=2-1/s$ for $1/2<s<1$~\cite{Lundgren2020}. With the sub-Ohmic bath alone, the noise and damping vanish together at low frequencies, and the photon number remains finite.

In all three cases, NM-TWA at $N=10^8$ agrees with the exact solution within statistical error. We compare the photon numbers directly, because with the atomic bath the asymptotic exponents are reached only much closer to the critical point. With photon loss and the atomic bath, even the exact solution has not reached its asymptotic exponent at the smallest $\delta$ shown. A fit within the plotted range therefore gives an effective exponent, which the inset shows for photon loss and the atomic bath together as $s$ varies from the sub-Ohmic to the super-Ohmic regime. NM-TWA reproduces it within statistical error for every $s$.

When the memoryless photon loss and the atomic bath with memory act together at finite temperature, the thermal noise of the atomic bath exceeds its damping at $\omega\ll T$ by the factor $\coth(\omega/2T)\simeq2T/\omega$ in \cref{eq:sigmaK_main}, restoring $\nu=1$~\cite{Lundgren2020}. For NM-TWA this case requires no change in the equations of motion, since the temperature enters only through the noise correlation in \cref{eq:sigmaK_main}. The results of \cref{fig:exponents} show that NM-TWA captures how the low-frequency spectral density of a bath with memory determines the photon number near the superradiant transition. In this regime, the soft mode probes frequencies approaching zero, where a Lindblad description of the atomic bath does not apply. The linear equations of the exact solution, expanded about the polarized state, hold only in the normal phase, which is also the one considered in Refs.~\cite{Nagy2016,Lundgren2020}. NM-TWA does not rely on this expansion, and we apply it in the superradiant phase in \cref{sec:dicke_cavity,sec:thermalization}.

\subsubsection{Quantum thermalization}
\label{sec:thermalization}
In a system at equilibrium with a thermal bath, the response of the system and the spectrum of its fluctuations are not independent, since the quantum FDR ties them at every frequency~\cite{Weiss2012,Kamenev2011}. The FDR therefore provides a test of NM-TWA that does not require an exact solution. The test is not trivial, because a Markovian master equation, such as the Lindblad equation, can bring the system to a thermal state and so give the correct thermal averages of observables~\cite{BreuerPetruccione2002}, but it is not expected to reproduce the FDR~\cite{Fazio2025}. Indeed, the Lindblad equation evaluates the damping and the noise from the bath only at the transition frequencies of the system (\cref{sec:lindblad}), so the spectra of the system can obey the FDR only there, and reproducing it at every frequency requires a non-Markovian treatment. NM-TWA provides such a treatment, since it keeps the whole spectral density of the bath and the whole factor $\coth(\omega/2T)$ of \cref{eq:sigmaK_main}. For nonlinear equations of motion, however, the truncation is an approximation, so it remains to be verified that the resulting spectra obey the FDR.

\emph{Model.} We return to the Dicke model of \cref{eq:H} and couple the atoms to a bath of harmonic oscillators. Here the atoms couple to the bath through $\hat S^x$, rather than through $\hat S^-$ as in \cref{sec:dicke_spinbath}. We do not include memoryless photon loss, whose noise does not obey the FDR and would keep the system away from a thermal state~\cite{sieberer2025universality}. The Hamiltonian is
\begin{equation}
  \hat H_{\rm FDR} = \hat H_{\rm D}
     + \frac{\hat S^x}{\sqrt N}\sum_k
       \big(\lambda_k^{*}\hat b_k + \lambda_k\hat b_k^\dagger\big)
     + \sum_k \omega_k \hat b_k^\dagger \hat b_k .
  \label{eq:Hfdr}
\end{equation}
The bath modes $\hat b_k$, with frequencies $\omega_k$, couple to the atoms with strengths $\lambda_k$. The bath is initially in thermal equilibrium at temperature $T$. Its spectral density $J_{\rm FDR}$, corresponding to $J_{nm}$ in \cref{sec:protocol} for the single coupling operator $\hat S^x/\sqrt N$, is sub-Ohmic,
\begin{equation}
  J_{\rm FDR}(\omega) = \gamma\,\omega_c^{1-s}\,\omega^s\,e^{-\omega/\omega_c},
  \qquad s = \tfrac12 ,
  \label{eq:Jfdr}
\end{equation}
where, unlike in \cref{eq:J}, the cutoff is exponential and the dimensionless coupling $\gamma$ is defined relative to the cutoff frequency $\omega_c$. As in \cref{sec:dicke_spinbath}, the sub-Ohmic spectral density gives rise to a long bath memory, making the test stringent. The atoms exchange energy directly with the bath, while the cavity does so through its coupling $g$ to the atoms. We therefore examine the thermalization of both sectors.

\emph{Equations of motion.} We represent the atoms and cavity by the classical spin $\mathbf S$ and amplitude $a$, as in \cref{sec:dicke_spinbath}. The bath couples through $A=S^x/\sqrt N$, and \cref{eq:semiclassical_eom} gives
\begin{align}
  \dot a &= -i\omega_0 a - i \tfrac{g}{\sqrt N} S^x,
    \label{eq:fdreoma}\\
  \dot{\mathbf S} &= \Big(\tfrac{2g}{\sqrt N}\,\mathrm{Re}\,a
      + \tfrac{2}{\sqrt N}\,\mathrm{Re}\,F(t),\,0,\,\omega_z\Big)
      \times\mathbf S,
    \label{eq:fdreomb}
\end{align}
where the bath force $F$ is given by \cref{eq:force}.

\emph{Results.} For an observable $\hat{\mathcal O}$, the FDR relates the absorptive part $\chi''_{\mathcal O}(\omega)$ of its linear response to the spectrum $S_{\mathcal O}(\omega)$ of its fluctuations:
\begin{equation}
  \chi''_{\mathcal O}(\omega) =
  \tanh\!\Big(\frac{\omega}{2T}\Big)\,S_{\mathcal O}(\omega).
  \label{eq:qfdr}
\end{equation}
Here $\chi''_{\mathcal O}$ is the imaginary part of the Fourier transform of the response function $\chi_{\mathcal O}(t)=i\theta(t)\langle[\hat{\mathcal O}(t),\hat{\mathcal O}(0)]\rangle$~\cite{altland2010condensed}. The fluctuation spectrum $S_{\mathcal O}$ is the Fourier transform of the symmetrized correlation function $C_{\mathcal O}(t)=\frac12\langle\{\delta\hat{\mathcal O}(t),\delta\hat{\mathcal O}(0)\}\rangle$, where $\delta\hat{\mathcal O}=\hat{\mathcal O}-\langle\hat{\mathcal O}\rangle$. At frequencies small compared with the temperature, the factor $\tanh(\omega/2T)$ approaches its classical limit, $\omega/2T$.

\begin{figure}[tbp]
  \includegraphics[width=\columnwidth]{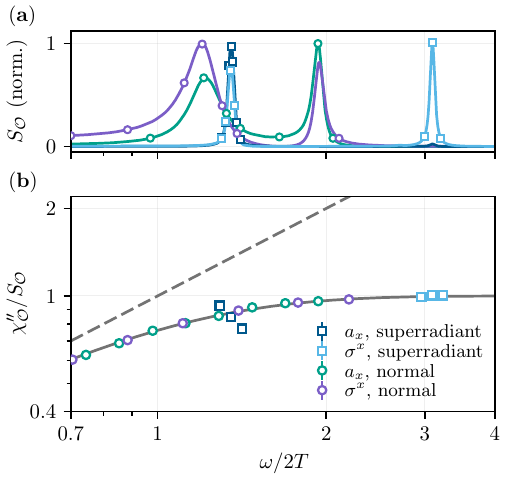}
  \caption{Fluctuations and response of the cavity quadrature $a_x$ and of the polarization $\sigma^x$ against $\omega/2T$, from NM-TWA with the bath coupled to the atoms. (a)~Fluctuation spectrum $S_{\mathcal O}$ (lines) and its value $\chi''_{\mathcal O}/\tanh(\omega/2T)$ predicted by the FDR from the absorptive part $\chi''_{\mathcal O}$ of the response (markers), both normalized by the maximum of $S_{\mathcal O}$. (b)~Ratio $\chi''_{\mathcal O}/S_{\mathcal O}$ compared with the quantum FDR, $\tanh(\omega/2T)$ (solid line), and its classical limit $\omega/2T$ (dashed line). The couplings of the normal and superradiant phases are $g=0.4\,\omega_0$ and $g=1.2\,\omega_0$, respectively. Other parameters are given by $\omega_z=\omega_0$, $T=0.3\,\omega_0$, $\gamma=0.1$, $\omega_c=2\,\omega_0$, $s=1/2$ and $N=512$.}
  \label{fig:fdr}
\end{figure}

\Cref{fig:fdr} shows the results for the cavity quadrature $a_x=a+a^*$ and the polarization $\sigma^x=2S^x/N$. After the system approaches its steady state, we obtain $S_{\mathcal O}$ from the correlations of the unperturbed trajectories, and $\chi_{\mathcal O}$ from the difference in $\langle\hat{\mathcal O}\rangle$ between two runs with the same initial conditions and noise, one of them with a weak, short pulse that couples to $\hat{\mathcal O}$~\cite{Berg2009,Chelpanova2026}. We consider one coupling in the normal phase and one in the superradiant phase. Without the bath, the transition occurs at $g_c=\omega_0$, as follows from \cref{eq:gc} with $\kappa=0$ and $\omega_z=\omega_0$. With the bath, the static part of the memory integral, which no counterterm cancels here, reduces the critical coupling to $g_c\simeq0.8\,\omega_0$, which lies between the two couplings.

\Cref{fig:fdr}(a) shows the atomic and cavity spectra in the normal and superradiant phases. In the normal phase both spectra have the two peaks characteristic of polaritons, which arise from the hybridization of cavity and atomic excitations~\cite{EmaryBrandes2003}. The lower peak, which is the more atom-like one, is broader than the upper, since the atoms couple directly to the bath. In the superradiant phase, the lower polariton becomes predominantly photon-like and is probed by $a_x$, while the upper polariton becomes atom-like and is probed by $\sigma^x$~\cite{EmaryBrandes2003}. Consequently, the bath primarily damps the upper polariton, which has the broader peak, although the logarithmic frequency axis makes it look narrower.

\Cref{fig:fdr}(b) shows the main result of this section by comparing $\chi''_{\mathcal O}/S_{\mathcal O}$ with the exact value $\tanh(\omega/2T)$ given by the FDR, together with its classical limit $\omega/2T$. In the normal phase the ratio follows the quantum FDR for both observables. In the superradiant phase the same holds for $\sigma^x$ near the upper polariton, where the quantum FDR and its classical limit differ most.

For the lower polariton in the superradiant phase, the ratio for $a_x$ lies slightly below the quantum FDR at the peak, with larger deviations on its sides, above the FDR at lower frequencies and below it at higher ones. We attribute these deviations mainly to the truncation of the nonlinear dynamics, and not to the memory kernel and the noise correlation of the bath, which are kept exactly (\cref{app:A}). For linear equations of motion the truncation is exact, and the modes reach the quantum thermal state~\cite{Weiss2012}. Indeed, when we linearize the equations of motion about the superradiant mean-field state and keep the same kernel and noise, the ratio for $a_x$ follows the quantum FDR across the lower polariton within statistical error. The coupling of the collective spin to the cavity and to the bath, however, makes the equations of motion nonlinear and allows the polaritons to exchange energy. In a quantum system, this exchange cannot lower the energy of a mode below its zero-point value. Classical trajectories include the zero-point energy through the initial conditions and the noise, but nothing distinguishes it from thermal energy, so the nonlinear terms can transfer it from one mode to another. This effect is known as zero-point energy leakage~\cite{Habershon2009,Brieuc2016}. The bath counteracts it by restoring the quantum fluctuations of the modes that it damps. The lower polariton is mostly photonic and only weakly damped by the bath on the atoms, which is consistent with the excess of fluctuations at its peak.

Apart from these deviations, both the atoms and the cavity obey the quantum FDR and not its classical limit, although only the atoms are coupled to the bath. NM-TWA thus captures the quantum thermalization of both sectors, including their fluctuations and response away from the transition frequencies, where a Lindblad description is not expected to hold.

\subsection{Driven-dissipative Lipkin--Meshkov--Glick model}
\label{sec:lmg}
NM-TWA treats time-dependent and time-independent Hamiltonians on the same footing. This enables us to treat drives of any shape, such as periodic drives, pulses and ramps. Master equations, by contrast, are in general hard to derive for a time-dependent Hamiltonian. For an arbitrary drive, the available derivations rest on additional assumptions, such as slow driving~\cite{Albash2012} or a coarse-graining in time~\cite{Yamaguchi2017,Mozgunov2020}, while phenomenological approaches come with no guarantee of accuracy~\cite{Mozgunov2020}. For a periodic drive, one can write the master equation in the basis of the Floquet states of the system~\cite{Kohler1997,GrifoniHanggi1998,Vorberg2013,Vorberg2015,Eckardt2017,Schnell2020}. A periodic drive is thus a case study in which NM-TWA can be directly compared with master equations on their own ground. We choose a drive across a quantum critical point, a challenging case for master equations, since at such a point the gap closes for $N\to\infty$ and the drive mixes many energy levels.

The two most widely employed master equations are Redfield's and Lindblad's. The Redfield equation needs fewer approximations and is generally the more accurate one at weak coupling~\cite{Hartmann2020}. The Lindblad equation follows from it through a further, secular approximation, which drops the couplings that the bath induces between transitions and holds when the transition frequencies differ by much more than a linewidth~\cite{Blumel1991,GrifoniHanggi1998}. Written in the basis of Floquet states, the Lindblad equation is the standard Floquet--Born--Markov master equation~\cite{Blumel1991,Kohler1997,GrifoniHanggi1998}, used more recently for driven-dissipative quantum gases~\cite{Vorberg2013,Vorberg2015}.

NM-TWA does not need Floquet states for periodically driven systems, but it drops the quantum corrections beyond the leading semiclassical ones, so its accuracy at a critical point has to be established. We therefore compare NM-TWA, the Redfield equation and the Lindblad equation (\cref{app:lmg}) with the solution of the hierarchical equations of motion (HEOM)~\cite{TanimuraKubo1989,Tanimura2020}. HEOM is exact for a bath correlation function written as a sum of exponentials, and it serves as our reference once the correlation function of the bath is fitted in this form, here with four exponentials.

\emph{Model.} We consider the Lipkin--Meshkov--Glick model~\cite{Ribeiro2007} of $N$ spins one-half, coupled all to all through their $z$ components, in a transverse field with a static part and a periodic drive~\cite{Das2006,Russomanno2015}, described by the Hamiltonian
\begin{equation}
  \hat H_S(t) = -\frac{2U}{N}\,(\hat S^z)^2
    - 2\big[\Delta_s + \Delta_d \cos(\Omega t)\big]\, \hat S^x ,
  \label{eq:lmg}
\end{equation}
where $U$ is the exchange coupling, which we take as the unit of energy, $\Delta_s$ the static field, $\Delta_d$ the drive amplitude and $\Omega$ the drive frequency. For $N\to\infty$ the model becomes classical and is described exactly by the unit vector $\mathbf m=2\mathbf S/N$, where $\mathbf S$ is the classical collective spin of \cref{sec:dicke_cavity}. In a static field, the $\mathbb Z_2$ symmetry $\hat S^z\to-\hat S^z$ is spontaneously broken as $\Delta_s$ is lowered below $U$, giving a finite magnetization $\langle\hat S^z\rangle\neq0$. At $\Delta_s=U$ the isolated system has a critical point~\cite{Dusuel2004,Dusuel2005}, which is marked by the vanishing of the gap between the ground state and the lowest excitation. In the ordered phase the ground state is twofold degenerate for $N\to\infty$. In this limit the gap above the ground state equals the frequency of small classical oscillations of $\mathbf m$ about the minimum of the energy, $2\sqrt{U^2-\Delta_s^2}$ in the ordered phase and $2\sqrt{\Delta_s(\Delta_s-U)}$ above the critical field. At finite $N$ the gap stays open, but at $\Delta_s=U$ it shrinks as $N^{-1/3}$~\cite{Dusuel2004}, whereas in the ordered phase the gap above the two nearly degenerate lowest levels remains finite for $N\to\infty$. Hence near the critical point the drive populates many more levels than deep in the ordered phase.

\begin{figure}[!tbp]
  \includegraphics[width=\columnwidth]{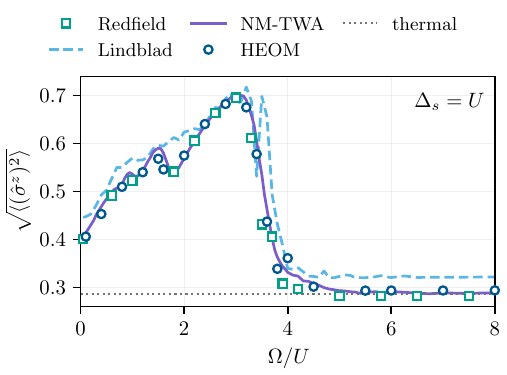}
  \caption{Order parameter $\sqrt{\langle(\hat\sigma^z)^2\rangle}$ of the driven Lipkin--Meshkov--Glick model of \cref{eq:lmg} against the drive frequency $\Omega$, at the critical static field $\Delta_s=U$, for $N=64$ spins, a drive amplitude $\Delta_d=0.3U$ and an Ohmic bath at the temperature $T=0.4U$, with $\gamma=0.026$ and $\omega_c=5U$. The HEOM circles are the reference solution. The Redfield squares at $3.7U$ and above $4U$ come from periodic density matrices with small negative eigenvalues. The dotted line marks the order parameter of the undriven spin in its thermal state at the temperature of the bath. The statistical errors of NM-TWA are smaller than the width of the line.}
  \label{fig:methods}
\end{figure}

We couple the spin component $\hat S^x/\sqrt N$ to a thermal Ohmic bath with the spectral density $J(\omega)=\gamma\,\omega\,e^{-\omega/\omega_c}$, where $\gamma$ is a dimensionless coupling and $\omega_c$ the cutoff, with values given in the caption of \cref{fig:methods}. We choose a weakly coupled bath to allow the comparison with the master equations, which are valid only at weak coupling. We take the critical static field $\Delta_s=U$, $N=64$ and the drive amplitude $\Delta_d=0.3U$, so that the drive moves the field back and forth across the critical point.

\emph{Equations of motion.} With the kernel and noise that $J(\omega)$ gives for a Hermitian coupling operator (\cref{eq:herm_kernels}), \cref{eq:semiclassical_eom,eq:force} yield the precession of $\mathbf m$ in an effective field $\mathbf b$
\begin{equation}
  \dot{\mathbf{m}} = \mathbf{m}\times\mathbf{b},
  \qquad
  \mathbf{b} = \big(2\Delta(t) + b_{\rm bath},\; 0,\; 2U m^z\big),
  \label{eq:lmgeom}
\end{equation}
where $\Delta(t)=\Delta_s+\Delta_d\cos\Omega t$ is the transverse field and $b_{\rm bath}$ the field exerted by the bath through \cref{eq:force}:
\begin{equation}
  b_{\rm bath}(t) = \int_0^{t}\!d\tau\,\mathrm{Re}\,\Sigma^R(\tau)\,m^x(t-\tau)
    - \frac{2\,\mathrm{Re}\,\xi(t)}{\sqrt{N}} .
  \label{eq:lmgby}
\end{equation}

\emph{Results.} At long times the spin settles into a periodic state, which oscillates at the frequency of the drive. The $\mathbb Z_2$ symmetry is broken only for $N\to\infty$, so at finite $N$ it is restored and $\langle\hat\sigma^z\rangle=0$, where $\hat\sigma^z=2\hat S^z/N$ is the operator whose classical value is $m^z$. The natural order parameter is therefore $\sqrt{\langle(\hat\sigma^z)^2\rangle}$. For NM-TWA and HEOM, $\langle(\hat\sigma^z)^2\rangle$ is averaged over the late times of a run of fixed length and, in NM-TWA, also over the trajectories. For the master equations it is averaged over one period of their periodic state.   The dotted line in \cref{fig:methods} marks its value for the undriven spin at $\Delta_s=U$, in the thermal state at the temperature of the bath.

Even the slowest drives raise the order parameter above this thermal value, as \cref{fig:methods} shows. These drives, with $\Omega\lesssim0.1U$, are slow compared with the gap, which at $N=64$ is still open. The drive couples through $\hat S^x$, which commutes with the parity $e^{-i\pi\hat S^x}$ that reverses $\hat S^z$, so it only connects levels of equal parity, and the separation of these levels stays well above the drive frequency during the whole sweep. The spin therefore follows the instantaneous levels of the Hamiltonian adiabatically. Within a period, the order parameter is much larger than at the critical field when the field is below it, and smaller by much less when the field is above it, so that its average over a period exceeds the thermal value.

As the drive frequency grows, the order parameter rises, with a dip at intermediate frequencies, to a maximum and then falls. The fall occurs because the drive excites the spin only while its frequency does not exceed those of the transitions that it induces. Before the maximum, a faster drive lifts the spin out of the levels it follows at slow driving and into higher ones. Averaged over a period of the drive, these levels carry a larger $\langle(\hat\sigma^z)^2\rangle$ than the levels from which the spin is excited, and the order parameter rises. Since the drive only connects levels of equal parity, it induces transitions mainly from each level to the second one above it. In the thermal state only the lowest levels are populated, and as $\Delta(t)$ sweeps from $\Delta_s-\Delta_d$ to $\Delta_s+\Delta_d$ the frequencies of their transitions lie between about $0.7U$ and $3U$, although the spectrum as a whole is far wider and grows with $N$. Once the drive frequency exceeds these transition frequencies, the drive can barely excite the spin, and the order parameter falls to a plateau close to its thermal value.

NM-TWA follows the HEOM solution over the whole range of drive frequencies. The relative difference between the two is largest where the order parameter falls steeply, at drive frequencies above that of the maximum. The difference between the two is expected to decrease with increasing $N$, since the corrections that the truncation neglects scale with the inverse spin length~\cite{Polkovnikov2010}.

Of the two master equations, the Redfield equation follows the HEOM solution at all drive frequencies, as NM-TWA does, although the periodic density matrix of the Redfield equation has small negative eigenvalues at fast drives. The Lindblad equation instead departs from the HEOM solution over most of the range and settles above it at fast drives. Since the Lindblad equation differs from the Redfield equation only by the secular approximation, and the Redfield equation stays close to the HEOM solution, this departure shows that the secular approximation loses accuracy for this drive across the critical point.

NM-TWA reaches its accuracy at a cost that does not depend on $N$, since every trajectory propagates the three components of $\mathbf m$ at any $N$. The Redfield equation instead acts on a density matrix with $(N+1)^2$ entries. Diagonalizing the map that evolves this matrix over one period, which gives its periodic state (\cref{app:lmg}), takes a time that grows as $N^6$ at large $N$. HEOM propagates a hierarchy of auxiliary density matrices, each as large as the density matrix of the spin. Their number grows with the number of exponentials of the fit and the depth of the hierarchy~\cite{Tanimura2020}. When the model is not collective, for instance because the spins interact at short range or couple to individual baths, every spin has to be propagated separately. The cost of NM-TWA then grows about linearly with $N$, as \cref{app:cost} shows for spins in a common bath, while in the absence of permutation symmetry the density matrix has $4^N$ entries. The Floquet form of the Redfield equation must also be built from the Floquet states and their transition frequencies (\cref{app:lmg}), while NM-TWA does not require  Floquet states, since the drive enters only through $\Delta(t)$ in \cref{eq:lmgeom}.

\section{Conclusions}
\label{sec:persp}
In this work we have introduced the non-Markovian truncated Wigner approximation, a phase-space method for driven open quantum systems beyond the validity of Lindblad descriptions. Its central idea is to integrate out the bath exactly and to apply the semiclassical approximation to the resulting dynamics of the system, so that the influence of the environment is entirely encoded in a memory kernel, fixed by the spectral density of the bath, and in colored noise, which depends in addition on the state of the bath.

We have benchmarked the method on problems that each isolate one mechanism for the breakdown of the Lindblad equation: a lossy cavity acting as a bath with memory on the atoms of the Dicke model (\cref{sec:dicke_cavity}); a sub-Ohmic bath that modifies the growth of the photon number near the superradiant transition (\cref{sec:dicke_spinbath}); a structured thermal bath that relaxes the system to a state obeying the quantum fluctuation--dissipation relation (\cref{sec:thermalization}); and a collective spin driven periodically across its critical point, where the secular approximation loses accuracy (\cref{sec:lmg}). The numerical cost is set by the memory time of the bath and by the number of classical variables, and not by the dimension of the Hilbert space or the number of bath modes. We now conclude by highlighting three directions for future work, with their potential impact on quantum simulation and computing with structured baths.

\subsection{Impact and perspectives}
A first direction is to apply the method to systems whose constituents couple individually to different environments. The benchmarks presented here involve collective couplings, yet, as already noted in the Introduction, the formalism does not rely on permutation symmetry. The equations apply unchanged when each spin couples to the environment through its own operator, and for spins one-half they can be combined with the star-product correction of \cref{sec:dicke_cavity}. In \cref{app:cost}, we show that when every spin is propagated separately the wall time grows about linearly with the number of spins, amounting to a few minutes for several thousand spins in a common bath on a single GPU. 

Trapped-ion quantum simulators are a natural platform for such applications. In these simulators, the internal state of each ion is coupled by spin-dependent optical forces to the vibrational modes of the crystal. This is precisely a model of the form considered in \cref{sec:protocol} with individual coupling to phonons. When the modes are far detuned, they can be adiabatically eliminated and yield conventional Ising interactions~\cite{PorrasCirac2004,Britton2012}, while closer to resonance they are excited and become entangled with the spins~\cite{Monroe2021,SafaviNaini2018}, so that the interactions they mediate are retarded (an effect that NM-TWA naturally incorporates). When some modes are far detuned and others close to resonance, the Ising interaction of the far-detuned modes enters the system Hamiltonian while the near-resonant modes act as the bath. Simulators of the spin-boson model, in which a single ion is coupled to a few vibrational modes that form its bath, have been proposed~\cite{Porras2008,Lemmer2018} and realized~\cite{Sun2025}. Scaling these experiments to many spins coupled to several modes   realizes spin-boson lattice models~\cite{Porras2008}, for which few theoretical methods are available at large sizes~\cite{Dylewsky2016,PineiroOrioli2017}. NM-TWA would be a valuable tool for exploring the non-equilibrium dynamics of these systems.

Quantum annealers are a second platform, in which each superconducting flux qubit is coupled to its own electromagnetic environment, which combines an Ohmic component with low-frequency noise of $1/f$ type~\cite{Paladino2014,Smirnov2018}. Up to two thousand qubits, coupled to each other by programmable Ising interactions, are swept across a quantum critical point~\cite{Gardas2018,Bando2020,King2022}, and, when the environment affects the dynamics, the secular approximation~\cite{Mozgunov2020}, the assumption of weak coupling~\cite{Bando2022} and, for low-frequency noise, the Markov approximation~\cite{Amin2009} can simultaneously fail. In NM-TWA, low-frequency noise with Gaussian statistics enters as colored noise on each spin, together with the corresponding memory term, while the annealing schedule would enter as a time-dependent field in the system Hamiltonian.

A second direction concerns dissipative state preparation. The idea that a suitably engineered reservoir can steer a quantum system into a desired and possibly entangled state dates back to early proposals with trapped ions~\cite{Poyatos1996}, and has since developed into a rich line of research, encompassing the preparation of many-body states and phases~\cite{Diehl2008,Verstraete2009} (for experimental realizations see~\cite{Krauter2011,Barreiro2011,Mi2024}). This body of work is formulated at the level of Lindblad jump operators. In practice, however, an engineered reservoir is an auxiliary degree of freedom of finite bandwidth, such as a lossy cavity mode, a cooled vibrational mode or a qubit that is periodically reset, and its Markovian description requires that it relax faster than it exchanges excitations with the system. Within this description, the rate of preparation is thus bounded by the bandwidth of the reservoir, while the preparation has to compete with uncontrolled sources of decoherence. The constraint is particularly severe in large ensembles, where the coupling to a common reservoir is collectively enhanced and adiabatic elimination remains valid only at the price of a slower protocol. Going beyond this bound requires a description of the system that retains the memory of the reservoir, instead of a Lindblad equation for the system alone. NM-TWA offers a way to study such protocols in large ensembles when the reservoir is harmonic, as a lossy cavity mode or a cooled vibrational mode is, since the finite bandwidth of the reservoir then enters through its spectral density.

The third direction   concerns the   notion of what is considered computationally `hard' in many-body light-matter dynamics. It is often taken for granted that only the experiment itself, operated as a quantum simulator, can predict the dynamics of interacting many-body systems coupled to a structured environment. We believe that this expectation can be challenged using NM-TWA. Two examples beyond collective models illustrate the point. The first is multimode cavity QED. In confocal cavities, atomic ensembles placed at different positions exchange photons through a large family of nearly degenerate transverse modes, which results in interactions of tunable range and alternating sign~\cite{Vaidya2018,Guo2019} and has recently opened the way to driven-dissipative spin glasses~\cite{Marsh2024,Kroeze2025}. Each ensemble behaves as a large spin, the most favorable situation for a semiclassical treatment, but it couples to the cavity through its own mode profile, so that the network as a whole has no collective variable, and the alternating sign of the interactions makes them frustrated. Rydberg blockade, in turn, could reduce each ensemble to an effective spin one-half~\cite{Marsh2024}. Photon-mediated interactions are customarily obtained by adiabatic elimination of the cavity modes, while going beyond this limit has so far relied on explicit cavity modes or on field-theoretical approaches~\cite{Hosseinabadi2024_short,Hosseinabadi2024}. Comparing NM-TWA with these experiments could help to delimit the operating regimes that are captured semiclassically, and thereby identify those that require a full quantum mechanical description.

The second example is waveguide QED~\cite{Sheremet2023}. For emitters coupled to a one-dimensional waveguide, the propagation time of photons cannot be neglected once it becomes comparable to the emission time, as for two distant emitters~\cite{Sinha2020}. In larger arrays the dynamics turns non-Markovian even when neighboring emitters are close and each is weakly coupled to the waveguide, because the propagation time across the whole array becomes comparable to the collectively enhanced emission time~\cite{Mukhopadhyay2026}. Matrix-product-state methods have been used to address systems with few emitters~\cite{PichlerZoller2016, Capurso2026}, and TWA with auxiliary modes to address large arrays~\cite{Zhang2026}. In NM-TWA the waveguide is integrated out, and for a linear dispersion and a frequency-independent coupling the equations of motion become delay differential equations for the classical spins, which can be solved for driven arrays far larger than those within reach of exact methods.

  The boundary between what requires a quantum simulator and what can be computed with semiclassical methods and large-scale GPU parallelization is, in our view, still to be drawn, and NM-TWA, together with the twax library that we are developing~\cite{twaxrepo}, can provide the means to explore it.

\section*{Data availability}
The data, analysis scripts and figure scripts that support the findings of
this article, with the numerical settings and convergence checks of each
figure, are openly available~\cite{NMTWArepo}. The simulations were run
with the twax library~\cite{twaxrepo}.

\begin{acknowledgments}
J.\,E.\,A.-G. and H.\,V.-P. acknowledge funding from the project
``Ampliaci\'on del uso de la mec\'anica cu\'antica desde el punto de vista
experimental y su relaci\'on con la teor\'ia, generando desarrollos en
tecnolog\'ias cu\'anticas \'utiles para metrolog\'ia y computaci\'on cu\'antica
a nivel nacional'', BPIN 2022000100133, from SGR of MINCIENCIAS, Gobierno de
Colombia.
This study was financed, in part, by the S\~ao Paulo Research Foundation
(FAPESP), Brasil. Process Number 2024/22542-4. J.\,M.
acknowledges support from the CAS Dean's office at the University at Buffalo.
Computations were performed in part at the Center for Computational Research
of the University at Buffalo~\cite{CCR}.

We used Claude Code (Anthropic), with Claude Opus models up to Opus 5.5 and
Claude Fable 5.2, for assistance in numerical simulations, analysis, figure
layouts,  and manuscript revision. The authors
specified every computation, directed and checked every change, and take full
responsibility for the content.
\end{acknowledgments}

\appendix

\section{Derivation of the semiclassical equations of motion}
\label[appendix]{app:A}

In this appendix we derive the equations of motion of NM-TWA, \cref{eq:semiclassical_eom,eq:force}, from the Keldysh path integral of the system and the bath, along the route by which Lindblad TWA was derived for bosonic fields~\cite{Sieberer2016,FossFeig2017,Yoneya2025} and for spins~\cite{Hosseinabadi2025}. The bath is integrated out exactly, and the only approximation is the TWA truncation of the resulting dynamics of the system~\cite{Polkovnikov2010}.

\subsection{Keldysh action}
\label[subappendix]{app:keldysh}

We write the coupling of \cref{eq:H_general} as $\sum_n(\hat A_n\hat B_n^\dagger+\hat A_n^\dagger\hat B_n)$, with $\hat B_n=\sum_k\lambda_{nk}^*\hat b_k$ as in \cref{sec:protocol}. We assume that at the initial time $t_0$ the system and the bath are uncorrelated and the bath is in a stationary Gaussian state, in or out of equilibrium, such as a thermal state or the vacuum of a lossy cavity. The Keldysh path integral expresses $\langle\hat{\mathcal O}(t)\rangle$ as an integral over fields $\phi^+$ on the forward branch, which evolves the ket, and $\phi^-$ on the backward branch, which evolves the bra~\cite{Kamenev2011,Sieberer2016}. For a bosonic mode these fields are the complex amplitudes of the mode, and for a spin one-half they are the vectors $2\mathbf S$ of the two branches, on a sphere of radius $\sqrt3$~\cite{Noel2026,Hartmann2026}. From the fields of the two branches we form the classical and quantum fields
\begin{equation}\label{eq:clq}
  \phi_{cl,q}=\frac{\phi^+\pm\phi^-}{\sqrt2}.
\end{equation}
The superscripts $\pm$ on a function of the fields, such as $H_S^\pm$, $A_n^\pm$ and $B_n^\pm$, denote its value on each branch, and $A_{n,cl}$, $A_{n,q}$, $B_{n,cl}$ and $B_{n,q}$ are the same combinations as in \cref{eq:clq}. The expectation value is then
\begin{equation}\label{eq:exact_observable}
    \langle\hat{\mathcal{O}}(t)\rangle = \!\int\!\mathcal{D}\phi_{cl}\,\mathcal{D}\phi_q\,
    \mathcal{O}_W(\phi(t))\, e^{i\mathcal{S}[\phi_{cl},\phi_q]}\, \rho_W(\phi(t_0)),
\end{equation}
where $\phi=\phi_{cl}/\sqrt2$ is the mean of the two branches, $\mathcal D\phi_{cl}\,\mathcal D\phi_q$ is the measure of the path integral, the initial state enters through its Wigner function $\rho_W$ and the observable through its Weyl symbol $\mathcal O_W$~\cite{Polkovnikov2010}. The integral over the bath fields is implicit. The action $\mathcal S$ has three parts. The system part is $\mathcal S_s=\mathcal S_0-\int dt\,(H_S^+-H_S^-)$, where the kinetic term $\mathcal S_0$ is fixed by the commutation relations of the system variables. The other two are the action of the free bath modes and the action $\mathcal S_{sb}$ of the coupling term, which follows from $A^+B^{+*}-A^-B^{-*}=A_{cl}B_q^*+A_qB_{cl}^*$,
\begin{equation}\label{eq:Ssb}
  \mathcal{S}_{sb} = -\!\int\! dt\,\sum_n\big(A_{n,cl}B_{n,q}^* + A_{n,q}B_{n,cl}^*
    + \mathrm{c.c.}\big).
\end{equation}

\subsection{Integrating out the bath}
\label[subappendix]{app:elim}

The bath fields enter the action at most quadratically and couple to the system only through $A_{n,cl}$ and $A_{n,q}$. Since the bath is initially in a Gaussian state, its fields can be integrated out exactly~\cite{Caldeira1983,Kamenev2011}. The main requirement for this integration to be exact is that the operators $\hat B_n$ are linear in the bath fields. The coupling operators $\hat A_n$ of the system, by contrast, need not be linear in the system variables. Integrating out the bath adds to the system part $\mathcal S_s$ an effective action $\mathcal S_{\rm eff}$, which depends on the system alone and is nonlocal in time,
\begin{equation}\label{eq:Seff_components}
\begin{aligned}
  \mathcal{S}_{\rm eff} = \int\! dt\,dt'\sum_{nm}\Big[\,&A_{n,q}^*(t)\,\Sigma^R_{nm}(t-t')\, A_{m,cl}(t')\\
    &+ A_{n,cl}^*(t)\,\Sigma^A_{nm}(t-t')\, A_{m,q}(t')\\
    &+ A_{n,q}^*(t)\,\Sigma^K_{nm}(t-t')\, A_{m,q}(t')\,\Big].
\end{aligned}
\end{equation}
The retarded kernel $\Sigma^R$ is the memory kernel of \cref{eq:sigmaR_comm}. The advanced kernel $\Sigma^A_{nm}(\tau)=\Sigma^R_{mn}(-\tau)^*$ makes the second term the complex conjugate of the first, and the Keldysh kernel $\Sigma^K_{nm}(\tau)=i\langle\{\hat B_n(\tau),\hat B_m^\dagger(0)\}\rangle$ carries information about the state of the bath~\cite{Kamenev2011}. We call the terms with $\Sigma^R$ and $\Sigma^K$ the memory term and the noise term of the bath, respectively. Every term contains at least one quantum field, because the action vanishes when the two branches coincide, $\phi_q=0$. Up to this point no approximation has been made, so $\mathcal S_{\rm eff}$ contains the coupling to the bath to all orders, including the interactions that the bath mediates between the operators $\hat A_n$ and $\hat A_m$.  

Since $\Sigma^K$ is an anticommutator average, $-i$ times its Fourier transform is twice the symmetrized spectrum of the operators $\hat B_n$ and hence positive semidefinite. We can then use the Hubbard--Stratonovich transformation~\cite{Kamenev2011} to write the noise term as an average over complex Gaussian fields $\xi_n$,
\begin{equation}\label{eq:HS}
\begin{aligned}
  &e^{\,i\int dt\,dt'\sum_{nm}A_{n,q}^*(t)\,\Sigma^K_{nm}(t-t')\,A_{m,q}(t')}\\
  &\quad= \overline{e^{-i\sqrt2\int dt\,\sum_n[A_{n,q}^*(t)\,\xi_n(t)+\xi_n^*(t)A_{n,q}(t)]}} ,
\end{aligned}
\end{equation}
with $\overline{\xi_n(t)\xi_m^*(t')}=-\tfrac{i}{2}\Sigma^K_{nm}(t-t')$, which is \cref{eq:noise_corr}, and $\overline{\xi_n\xi_m}=0$.

The TWA truncation keeps the action only to linear order in the quantum fields. The kernels are kept exactly, without a Markov or any other approximation in time. To this order $A_{m,cl}=\sqrt2\,A_m(\phi)$ in the memory term, and for each realization of the noise the memory and noise terms combine into
\begin{equation}\label{eq:Seff_linear}
  \mathcal{S}_{\rm eff} \to -\sqrt2\!\int\! dt\sum_n\big[A_{n,q}^*(t)\,F_n(t)+\mathrm{c.c.}\big],
\end{equation}
with the force $F_n$ of \cref{eq:force}. Likewise, the values of any function $Y$ of the system variables on the two branches differ by $Y^+-Y^-=\sqrt2\,\phi_{q,\mu}\, \partial Y/\partial\phi_\mu$, with a sum over repeated indices, and the kinetic term becomes $\sqrt2\int dt\,\phi_{q,\mu}(P^{-1})_{\mu\nu}\dot\phi_\nu$, with the Poisson tensor $P_{\mu\nu}=\{\phi_\mu,\phi_\nu\}_p$. For a spin, the variables $\phi_\mu$ are here the two angles that give the direction of $\mathbf S$, for which the Poisson tensor can be inverted~\cite{Hosseinabadi2025}. The action for one realization of the noise, $\sqrt2\int dt\,\phi_{q,\mu}[(P^{-1})_{\mu\nu}\dot\phi_\nu-\partial H_{\rm eff}/\partial\phi_\mu]$, with the effective Hamiltonian $H_{\rm eff}(t)=H_S+\sum_n[A_nF_n^*(t)+A_n^*F_n(t)]$ of \cref{eq:Heff}, is then linear in $\phi_q$. The integral over $\phi_q$ therefore imposes $\dot\phi_\mu=\{\phi_\mu,H_{\rm eff}\}_p$, which is \cref{eq:semiclassical_eom}. \Cref{eq:exact_observable} becomes the average over initial conditions drawn from $\rho_W$ and over noise realizations, as in \cref{eq:avg}~\cite{Polkovnikov2010,Kamenev2011}. The terms that the truncation drops do not affect the averages when the equations of motion are linear, and otherwise their effect scales with the inverse length of a spin or the inverse occupation of a bosonic mode~\cite{Polkovnikov2003,Polkovnikov2010,Pappalardi2018}. For spins one-half, whose inverse length is not small, the star-product correction of \cref{sec:dicke_cavity} restores, at second order in the coupling, the effect on the average spin of the terms dropped from the memory term. A memoryless bath gives white noise, which we read in the Stratonovich sense, as Ref.~\cite{Hosseinabadi2025} does for Lindblad TWA.

For a Hermitian coupling operator, $A$ is real and enters \cref{eq:Heff} through $A(F+F^*)$, so that the bath acts only through $2\,\mathrm{Re}\,F$, with the memory kernel $2\,\mathrm{Re}\,\Sigma^R$ and the noise $2\,\mathrm{Re}\,\xi$. \Cref{eq:sigmaR_main,eq:sigmaK_main} then give
\begin{equation}\label{eq:herm_kernels}
\begin{split}
  2\,\mathrm{Re}\,\Sigma^R(\tau)&=2\,\theta(\tau)\int_0^\infty\! d\omega\,J(\omega)\sin\omega\tau ,\\
  \overline{2\,\mathrm{Re}\,\xi(t)\,2\,\mathrm{Re}\,\xi(t')}&=\int_0^\infty\! d\omega\,J(\omega)\coth\frac{\omega}{2T}\cos\omega(t-t') .
\end{split}
\end{equation}

\section{Integrating out the cavity}
\label[appendix]{app:cavity}

We derive the memory kernel and the noise of \cref{sec:dicke_cavity}, write the star-product correction in terms of this kernel, and test the corrected NM-TWA against the exact solution for a single atom. The photon loss comes from the coupling $\hat a\sum_q\eta_q\hat c_q^\dagger+\mathrm{h.c.}$ of the cavity mode to the modes $\hat c_q$ of the electromagnetic field outside the cavity, where $\omega_q$ is the frequency of mode $q$ and $\eta_q$ its coupling strength. The spectral density $J_\kappa$ of these modes is taken flat,
\begin{equation}
  J_{\kappa}(\omega) = \sum_q|\eta_q|^2\delta(\omega-\omega_q) = \frac{\kappa}{\pi} ,
  \label{eq:Jkappa}
\end{equation}
and extended to all frequencies, which makes the loss memoryless, with the jump operator $\sqrt{2\kappa}\,\hat a$~\cite{GardinerZoller2004}. The modes of negative frequency that this extension adds are unphysical, so that \cref{eq:Jkappa} describes a real cavity only near $\omega_0$ and for $\kappa\ll\omega_0$. The exact Lindblad solution rests on the same approximation, so NM-TWA and the exact solution describe the same model. Integrating out the modes outside the cavity gives \cref{eq:eomcavopen} for the amplitude of the cavity, whose solution is
\begin{equation}
\begin{split}
  a(t)={}&a_{\rm f}(t)-i\frac{g}{\sqrt N}\int_0^t\!d\tau\,e^{-(i\omega_0+\kappa)\tau}S^x(t-\tau),\\
  a_{\rm f}(t)={}&e^{-(i\omega_0+\kappa)t}a(0)+\int_0^t\!d\tau\,e^{-(i\omega_0+\kappa)\tau}\xi_{\rm loss}(t-\tau),
\end{split}
\label{eq:cavsol}
\end{equation}
where $a_{\rm f}$ is the free field of the cavity, that is, its field without the atoms. The atoms couple only to the quadrature $F_{\rm cav}=2\,\mathrm{Re}\,a$. Since $2\,\mathrm{Re}\,[-ie^{-(i\omega_0+\kappa)\tau}]=-\Sigma^R_{\rm cav}(\tau)$, the second term of $a$ gives the memory term of \cref{eq:elim} with the kernel of \cref{eq:cavkernel}. This kernel has the form of \cref{eq:herm_kernels}, with the spectral density
\begin{equation}
  J_{\rm cav}(\omega)=\frac{1}{\pi}\big[\mathcal L_+(\omega)-\mathcal L_-(\omega)\big],
  \label{eq:Jcav_lor}
\end{equation}
where $\mathcal L_\pm(\omega)=\kappa/[\kappa^2+(\omega\mp\omega_0)^2]$ are Lorentzians of width $\kappa$ centered at $\pm\omega_0$. This is the $J_{\rm cav}$ of \cref{eq:Jcav}. The free field gives the noise $\xi_{\rm cav}=2\,\mathrm{Re}\,a_{\rm f}$. For a cavity mode initialized in the vacuum, the correlation of the free field, averaged over the noise and over the initial amplitude $a(0)$, reads $\overline{a_{\rm f}(t)a_{\rm f}^*(t')}=\tfrac12e^{-i\omega_0(t-t')-\kappa|t-t'|}$, which gives \cref{eq:cavnoise}.

\begin{figure}[tbp]
  \includegraphics[width=\columnwidth]{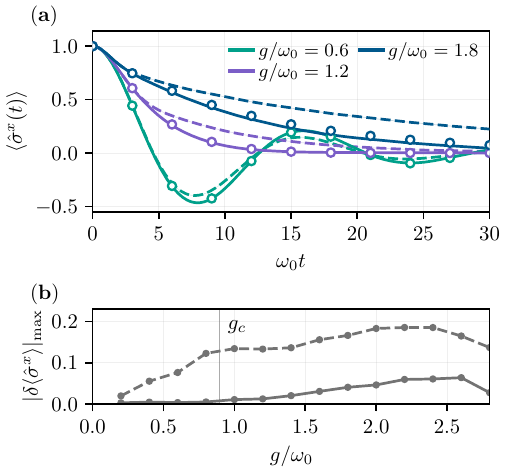}
  \caption{(a)~Polarization $\langle\hat\sigma^x(t)\rangle$ of one atom in the quantum Rabi model ($N=1$) against time, at the couplings $g=0.6$, $1.2$ and $1.8\,\omega_0$ of \cref{fig:rabi}(b), shown in different colors. NM-TWA with the cavity integrated out is shown without the correction (dashed) and with the star-product correction (solid), and the exact Lindblad solution as open circles. The standard errors are smaller than the width of the lines. (b)~Largest deviation $|\delta\langle\hat\sigma^x\rangle|_{\max}$ of $\langle\hat\sigma^x(t)\rangle$ from the exact solution over the times of (a) against $g$, at the computed couplings (dots), without and with the correction (gray, same line styles). The vertical line marks the coupling $g_c$ of \cref{eq:gc}. Here $\omega_z=0.4\,\omega_0$ and $\kappa=\omega_0$.}
  \label{fig:persp}
\end{figure}

The noise of \cref{eq:cavnoise} does not obey the FDR. Its spectrum is $\mathcal L_++\mathcal L_-$ and that of the memory kernel is $\mathcal L_+-\mathcal L_-$, whereas at zero temperature the FDR requires the two to be equal at positive frequencies. The difference comes from the unphysical outside modes at negative frequency, for which the vacuum is the state of highest energy and not the ground state. It is small for $\kappa\ll\omega_0$ near the resonance, where $\mathcal L_-$ is negligible, but not at $\kappa=\omega_0$, the value used here. The exact Lindblad solution contains the same noise.

The first part of the star-product correction of \cref{sec:dicke_cavity} subtracts from the memory term of \cref{eq:elim} the component of $S^x(t-\tau)$ that is proportional to $S^x(t)$. For a spin that precesses freely about $z$ this component is $\cos(\omega_z\tau)\,S^x(t)$, so that for one atom the force becomes
\begin{equation}\label{eq:spin_repair}
\begin{split}
  F_{\rm cav}(t)={}&\xi_{\rm cav}(t)\\
  &-g\!\int_0^t\!d\tau\,\Sigma^R_{\rm cav}(\tau)
  \big[S^x(t-\tau)-\cos(\omega_z\tau)\,S^x(t)\big].
\end{split}
\end{equation}
The second part shifts the trajectories after each time step, as described in \cref{sec:dicke_cavity}.

The correction brings NM-TWA closer to the exact solution at every coupling shown in \cref{fig:persp}(b). Without it, the polarization decays too slowly at the two larger couplings of \cref{fig:persp}(a). The same holds for Lindblad TWA applied to the atom and the cavity, whose dynamics is identical to that of NM-TWA without the correction, because \cref{eq:cavsol} solves the equation of the cavity exactly.

For a single atom the value of $g_c$ does not mark the onset of a phase   transition, but we can use it to set the scale of the memory term. Assuming that the atom stays polarized along $x$, with $S^x=1/2$, this term acts as a static field along $x$ of strength $\tfrac{1}{2}g^2\int_0^\infty d\tau\,\Sigma^R_{\rm cav}(\tau)=g^2\omega_0/(\omega_0^2+\kappa^2)$. At $g=g_c$ this strength equals $\omega_z$, the field along $z$ in \cref{eq:eom}. The first part of the correction assumes that over the memory time $1/\kappa$ of the cavity the spin precesses freely about $z$. This holds to leading order in the coupling, and \cref{fig:persp}(b) shows that the corrected dynamics is closest to the exact solution for couplings up to about $g_c$. The correction   reduces the deviation at the largest couplings shown, well beyond $g_c$, although higher orders in the coupling gradually become important. At even larger couplings, beyond those shown, they outweigh the gain from the correction.

\section{Floquet master equations of the Lipkin--Meshkov--Glick model}
\label[appendix]{app:lmg}

The Redfield and Lindblad equations of \cref{sec:lmg} are written in the basis of the Floquet states of the driven spin. Here we define both equations and the periodic states that they reach at long times.

\emph{Redfield equation.} The spin couples through the operator $\hat A=\hat S^x/\sqrt N$ to the bath operator $\hat X=\hat B+\hat B^\dagger$, with $\hat B$ as defined below \cref{eq:force}. The bath enters both master equations through the correlation function $C(\tau)=\langle\hat X(\tau)\hat X(0)\rangle$. In the Born--Markov approximation the density matrix $\hat\rho$ of the spin obeys the Redfield equation~\cite{BreuerPetruccione2002}
\begin{equation}
  \begin{split}
  \frac{d\hat\rho}{dt} &= -i[\hat H_S(t),\hat\rho]
    - \big[\hat A,\,\hat\Lambda(t)\hat\rho-\hat\rho\,\hat\Lambda^\dagger(t)\big],\\
  \hat\Lambda(t) &= \int_0^\infty\! d\tau\, C(\tau)\,
    \hat U(t,t-\tau)\,\hat A\,\hat U^\dagger(t,t-\tau),
  \end{split}
  \label{eq:redfield}
\end{equation}
where $\hat U(t,t')$ is the evolution operator of $\hat H_S(t)$ and $\hat\Lambda(t)$ is the past evolution of $\hat A$ weighted by $C(\tau)$. We evaluate $\hat\Lambda(t)$ in the basis of the Floquet states $|u_a(t)\rangle$, which have the period of the drive and a quasienergy $\epsilon_a$ such that $e^{-i\epsilon_a t}|u_a(t)\rangle$ solves the Schr\"odinger equation. The matrix elements of $\hat A$ in these states are periodic as well, $\langle u_a(t)|\hat A|u_b(t)\rangle=\sum_k A^{(k)}_{ab}\,e^{-ik\Omega t}$ with integer $k$, so that $\hat A$ splits into one component for each transition frequency $\omega=\epsilon_b-\epsilon_a+k\Omega$, a difference of quasienergies shifted by $k$ times the drive frequency~\cite{Blumel1991,Kohler1997,GrifoniHanggi1998},
\begin{equation}
  \begin{split}
  \hat A &= \sum_\omega \hat A_\omega(t),\qquad
  \hat\Lambda(t) = \sum_\omega G(\omega)\,\hat A_\omega(t),\\
  \hat A_\omega(t) &= \sum_{\epsilon_b-\epsilon_a+k\Omega=\omega}
    A^{(k)}_{ab}\,e^{-ik\Omega t}\,|u_a(t)\rangle\langle u_b(t)|,
  \end{split}
  \label{eq:floquet_components}
\end{equation}
where $G(\omega)=\int_0^\infty d\tau\,e^{i\omega\tau}C(\tau)$. For brevity, we omit the argument $t$ of $\hat A_\omega$ in what follows. The component $\hat A_\omega$ takes the spin from the state $b$ to the state $a$ and gives the energy $\omega$ to the bath. The real part of $G$ sets the rates. It equals $\pi J(\omega)[n_B(\omega)+1]$ for emission into the bath ($\omega>0$) and $\pi J(|\omega|)\,n_B(|\omega|)$ for absorption from it ($\omega<0$);  both expressions tend to $\pi\gamma T$ as $\omega\to0$. The imaginary part of $G$ is a principal-value integral and gives the Lamb shift. With \cref{eq:floquet_components}, the Redfield equation, \cref{eq:redfield}, contains a term for every pair of components $\hat A_\omega$ and $\hat A_{\omega'}$. The terms with $\omega\neq\omega'$ couple different transitions with rates taken at different frequencies, so that the equation is not of Lindblad form and does not guarantee a positive density matrix~\cite{BreuerPetruccione2002}. This is the origin of the small negative eigenvalues mentioned in the caption of \cref{fig:methods}.

\emph{Lindblad equation.} The secular approximation keeps only the terms with $\omega=\omega'$. The Redfield equation then becomes the Lindblad equation~\cite{Blumel1991,Kohler1997,GrifoniHanggi1998}
\begin{equation}
  \begin{split}
  \frac{d\hat\rho}{dt} ={}& -i[\hat H_S(t)+\hat H_{\rm LS}(t),\hat\rho]
    + \sum_\omega 2\,\mathrm{Re}\,G(\omega)\\
    &\times\Big[\hat A_\omega\hat\rho\hat A_\omega^\dagger
    - \tfrac12\big\{\hat A_\omega^\dagger\hat A_\omega,\hat\rho\big\}\Big],\\
  \hat H_{\rm LS}(t) ={}& \sum_\omega \mathrm{Im}\,G(\omega)\,
    \hat A_\omega^\dagger\hat A_\omega .
  \end{split}
  \label{eq:floquet_lindblad}
\end{equation}
The coherences between nondegenerate Floquet states decay independently of the populations $p_a$, which obey the rate equation $dp_a/dt=\sum_{b}(W_{ab}\,p_b-W_{ba}\,p_a)$ with the rates $W_{ab}=2\sum_k|A^{(k)}_{ab}|^2\,\mathrm{Re}\,G(\epsilon_b-\epsilon_a+k\Omega)$ from $b$ to $a$. The periodic state is therefore diagonal in the Floquet states. The Lamb shift $\hat H_{\rm LS}$ is diagonal in these states too, so it shifts their quasienergies but does not enter the rate equation.

\emph{Periodic states.} The order parameter of \cref{fig:methods} is evaluated for both equations in their periodic state. For the Redfield equation a periodic state is an eigenvector with eigenvalue one of the map that evolves $\hat\rho$ over one period of the drive, and for the Lindblad equation it is a stationary solution of the rate equation. Since the Hamiltonian and the coupling operator conserve the parity $e^{-i\pi\hat S^x}$, each equation has one periodic state for each parity. We take their equal mixture. This is the state reached at long times from the initial state of NM-TWA, a spin coherent state along $\mathbf m=(1/2,0,\sqrt3/2)$, whose weights on the two parities are equal up to corrections exponentially small in $N$.

\begin{figure*}[t]
  \includegraphics[width=\textwidth]{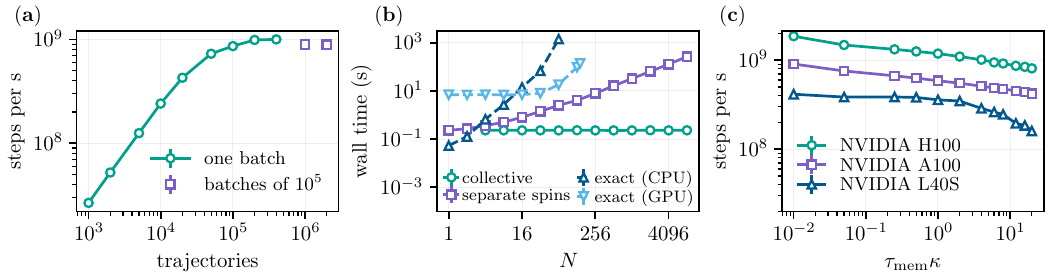}
  \caption{Cost of NM-TWA for the Dicke model of \cref{sec:dicke_cavity} with the cavity integrated out, without the star-product correction. (a)~Time steps computed per second on one NVIDIA H100, summed over all trajectories, against the number of trajectories, for the collective spin at $N=64$, in one batch (circles) and in batches of $10^5$ trajectories (squares). (b)~Wall time for $10^5$ trajectories against $N$, on one H100 for the collective spin (circles) and for $N$ separate spins (squares). The exact Lindblad solution is timed on the H100 (inverted triangles) and on its host CPU (triangles). (c)~Time steps computed per second, as in (a), against the memory cutoff $\tau_{\rm mem}$ for $10^5$ trajectories of the collective spin at $N=64$, on one H100 (circles), one A100 (squares) and one L40S (triangles). Points are medians over independent runs, with interquartile ranges smaller than the symbols. All runs have the length $20/\kappa$, and those of NM-TWA the time step $0.01/\omega_0$, with $\tau_{\rm mem}=12/\kappa$ in (a) and (b). Here $\omega_z=\kappa=g=\omega_0$.}
  \label{fig:cost}
\end{figure*}

\section{Numerical implementation}
\label[appendix]{app:numerics}

\looseness=-1 NM-TWA is implemented in the twax library~\cite{twaxrepo}, which is written in JAX~\cite{jax2018}. The simulations of this paper run in double precision on a GPU.  

\subsection{Integration}
\label[subappendix]{app:integration}

For a bath with memory, we draw the noise $\xi_n$ of each trajectory before the run, on the $M$ points $t=0,dt,\dots,(M-1)\,dt$ of the time grid, where $dt$ is the time step. We synthesize it from its spectrum $S_n$~\cite{ShinozukaDeodatis1991},
\begin{equation}\label{eq:noise_synth}
  \xi_n(t)=\frac{1}{\sqrt{M\,dt}}\sum_{l=0}^{M-1} \sqrt{S_n(\omega_l)}\;R_l\,
  e^{-i\omega_l t},
\end{equation}
\looseness=-1 where the $R_l$ are independent complex Gaussian numbers of unit variance and the $\omega_l$ are the frequencies of the discrete Fourier transform. The spectrum is the Fourier transform of \cref{eq:noise_corr} over all time differences $t-t'$, set to zero above the cutoff $\omega_{\max}$ that also bounds the frequency integral of the memory kernel. For a sub-Ohmic bath at finite temperature the spectrum diverges at $\omega=0$, where we replace it by its average over one frequency spacing. When the $\xi_n$ are correlated with each other, $\sqrt{S_n}$ becomes the square root of the matrix $S_{nm}(\omega_l)$ and the sum also runs over $m$. For a memoryless bath, the white noise is drawn once per time step and used in both stages of the scheme described next, as its convergence requires.

We integrate the equations of motion with a predictor-corrector scheme that converges to their Stratonovich solution. At each time step a spin rotates about the average of its fields in the predictor and corrector stages, which conserves its length, as the semi-implicit schemes of Ref.~\cite{Mentink2010} do. A cavity amplitude propagated together with the spins is advanced by the Heun method~\cite{KloedenPlaten1992}. We evaluate the memory integral of \cref{eq:force} by the trapezoidal rule over the stored past values of $A$, keeping only the delay times $t-t'$ up to the memory cutoff $\tau_{\rm mem}$.

\subsection{Performance}
\label[subappendix]{app:cost}

NM-TWA is well suited to GPUs, because its trajectories follow the same equations of motion, each with its own initial condition and noise, and can be advanced in parallel. A time step is one update of the classical variables of a trajectory from $t$ to $t+dt$, with the scheme of \cref{app:integration}. For a collective spin, the number of time steps computed per second, summed over all trajectories, increases with the number of trajectories until the GPU is fully used, and then saturates at about $10^9$ [\cref{fig:cost}(a)]. Until that point, additional trajectories reduce the statistical error at little cost. Beyond this threshold, larger ensembles are computed in successive batches at nearly the saturated rate.

A long memory is affordable as well, although the memory integral of \cref{eq:force} extends over the stored history of each trajectory. Evaluated directly, this integral requires a sum over the whole stored history at every time step. Instead, we go through the stored history only once every several time steps and compute its contribution to all of these steps together. At each step, only a short sum over the most recent times then remains to be added. As \cref{fig:cost}(c) shows, retaining the whole history of these runs instead of a single time step slows the simulation only by a factor of two to three on the three GPUs.

The main advantage of NM-TWA is its scaling with the system size, shown in \cref{fig:cost}(b). Since the method propagates classical variables instead of a density matrix, its wall time is set by the number of these variables, and not by the dimension of the Hilbert space. A collective spin has three components at any $N$, and $10^5$ trajectories take the same fraction of a second for a few atoms as for several thousand. When every spin is propagated separately, as a model without permutation symmetry requires, the wall time grows about linearly with $N$ and is only a few minutes for several thousand spins that couple equally to a common bath. The scaling remains linear when each spin has its own bath. When the bath correlates spins with different couplings, the cost of a time step grows at most quadratically, with one memory integral per pair. 

For comparison, \cref{fig:cost}(b) also shows the exact Lindblad solution, which we compute with QuTiP~\cite{Johansson2013} in the permutation-symmetric sector. This is the most favorable case for an exact method, because the number of atomic states grows only linearly with $N$. Even so, the wall time rises steeply at large $N$, on the GPU as well as on the CPU. At $N=64$ the exact solution on the GPU takes almost two orders of magnitude longer than NM-TWA for the collective spin. Without permutation symmetry the dimension of the Hilbert space grows exponentially with $N$, which restricts exact solutions to small systems. NM-TWA instead brings the dynamics of thousands of spins coupled to a bath with memory within reach of a single GPU.

\FloatBarrier

\interlinepenalty=300
\bibliography{refs}

\end{document}